\documentclass[10pt,a4paper]{article}

\usepackage[T1]{fontenc}
\usepackage[utf8]{inputenc}
\usepackage{lmodern}
\usepackage[margin=2.5cm]{geometry}
\usepackage{graphicx}
\usepackage{xcolor}
\usepackage{subcaption}
\usepackage{mathtools}
\usepackage{overpic}
\usepackage{amsmath,mathrsfs}
\usepackage{amssymb,amsfonts}
\usepackage[bbgreekl]{mathbbol}
\usepackage{braket}
\usepackage{caption}
\usepackage{float}
\usepackage{import}
\usepackage{transparent}
\usepackage{upgreek}
\usepackage[numbers,sort&compress]{natbib}
\usepackage{url}
\usepackage{hyperref}
\hypersetup{colorlinks=true, linkcolor=black, citecolor=black, urlcolor=black}

\DeclareUnicodeCharacter{2010}{-}
\DeclareUnicodeCharacter{2011}{-}

\newcommand{\ve}[1]{\mathbf{#1}}
\renewcommand{\eqref}[1]{Eq.~\ref{#1}}

\usepackage{etoolbox}
\makeatletter
\def\figprime@{{}\active@math@prime}
\newcommand{\figureprimes}{\begingroup\lccode`\~=`\'\lowercase{\endgroup\let~}\figprime@}
\makeatother
\AtBeginEnvironment{figure}{\figureprimes}

\title{Negative chemotactic drift induced by surface-driven hydrodynamic interactions}

  \author{Tommaso Redaelli$^{1,*}$, Riccardo Foffi$^{1}$, Giovanni Stefano Ugolini$^{1}$ and Roman Stocker$^{1,*}$\\[1ex]
  {\small $^{1}$Institute of Environmental Engineering, Department of Civil, Environmental and Geomatic Engineering,}\\
  {\small ETH Zurich, Zurich, Switzerland}\\[0.5ex]
  {\small $^{*}$To whom correspondence should be addressed. E-mail: \texttt{tredaelli@ethz.ch}, \texttt{rstocker@ethz.ch}}}

\date{}

\begin{document}

\maketitle

\begin{abstract}
Many chemotactic bacteria inhabit tightly confined environments, like the gut, the porous matrix of soils or the surface of leaves, and must therefore navigate through fluids confined by solid boundaries or gas–liquid interfaces, which impose constraints on their motility. Swimming near surfaces generates hydrodynamic forces that impose torques on the swimmers, which in turn steer them into circular trajectories. Hydrodynamic torques are generally expected to suppress chemotaxis. Here, we derive an analytical expression for the chemotactic drift velocity of bacteria subject to a surface-induced hydrodynamic torque. Our analysis reveals the emergence of a drift component that is deflected relative to the direction of the chemical gradient. The deflection angle is determined by the bacterial reorientation rate and the magnitude of the hydrodynamic torque. For realistic, ecologically relevant parameters, the deflection can become strong enough to reverse the drift, so that bacteria migrate down an attractant gradient. Since many bacteria live and forage near surfaces, surface-induced hydrodynamic rotation may profoundly impact how bacteria find nutrients and colonize their environments.
    \end{abstract}
\bigskip



\section*{\label{sec:introduction}Introduction}

Chemotaxis is the directed movement of organisms along chemical gradients. For swimming bacteria, it is a key trait that supports nutrient acquisition, spatial exploration, and survival~\cite{Berg2004, adler1966, berg1985, keegstra2022}. Bacteria swim at speeds of tens to hundreds of micrometres per second~\cite{Berg2004} and their motion can be decomposed into distinct phases: runs, which are continuous swimming phases lasting $0.1$--$1\,$s~\cite{Wadhwa2022, Schavemaker2022, miyata2020},
punctuated by tumbles, brief pauses in propulsion during which cells change direction. In many species, chemotaxis is achieved by suppressing reorientations, thus prolonging runs, when moving towards more favourable conditions. The result is a net drift along the gradient direction~\cite{MacnabKoshland1972, Locsei2007, deGennes1977, Pankratova2018}, often quantified in terms of the chemotactic drift velocity~\cite{deGennes1977, Locsei2007}. 

To date, theoretical studies of bacterial chemotaxis have mostly focused on bacteria swimming in unbounded, bulk fluids, relating the drift velocity to the swimming dynamics and sensory response of individual cells~\cite{deGennes1977, Locsei2007, Taktikos2013, Pankratova2018}. In bulk, chemotaxis has been quantified across a wide spectrum of chemoattractant landscapes, from simple linear gradients~\cite{deGennes1977, Locsei2007} to complex, dynamically evolving chemical fields shaped by turbulent  mixing, ephemeral Gaussian pulses, and multiple, simultaneous chemotactic stimuli~\cite{TaylorStocker2012, brumley2019chemotactic, moore2024signal, brumley2020cutting}. The influence of bacterial motility parameters has also been investigated and it has been shown that chemotactic drift increases with directional persistence (how correlated the new swimming direction is with the old one, upon a reorientation)~\cite{LovelyDahlquist1975, Locsei2007} and with chemokinesis, whereby bacteria increase their swimming speed under more favourable chemical conditions~\cite{Garren2013, ArmitageSchmitt1997}. 

 In natural systems, bacteria often navigate environments characterized by a complex geometry, swimming close to solid and/or gaseous interfaces, as for example in the guts of organisms~\cite{furter2019}, porous soils~\cite{deAnna2017, Bhattacharjee2021}, leaf surfaces~\cite{Hockett2013, Moreira2015}, the rhizosphere~\cite{Castaneda2021}, and in marine environments near larger organisms such as fish or corals~\cite{Gao2021}. Experimental studies have demonstrated that confinement can substantially alter bacterial migration: bacteria navigating porous media exhibit modified motility and reorientation dynamics~\cite{Bhattacharjee2021, Beier2026, Yue2026}, with direct consequences for chemotactic performance~\cite{Yue2026}. 

In confined environments, motile cells are frequently observed to swim in close proximity to surfaces, driven by hydrodynamic attraction to such surfaces arising from the flow field they generate while swimming~\cite{Frymier1995, Lauga2006, Berke2008, furter2019, LopezLauga2014, Sipos2015, Wu2018}. Bacterial motility close to surfaces is impacted by hydrodynamic constraints that can alter tumbling behaviour~\cite{Junot2022} and reduce the diffusivity (i.e., the spatial spreading) of a population of cells~\cite{PerezIpina2019}. In addition, the rotation of flagella generates a flow that is altered by the surface slip condition, inducing a torque on the bacterium that causes it to swim along curved trajectories~\cite{Frymier1995,Lauga2006,Lauga2009,LopezLauga2014, furter2019} over timescales that can reach minutes~\cite{Junot2022}. The direction and intensity of this torque are determined by the slip condition imposed by the surface. For instance, \textit{Escherichia coli} bacteria swim along clockwise trajectories (as viewed from the bulk liquid) near a no-slip boundary, such as a solid surface, and counter-clockwise near a free-slip surface, such as an air--liquid interface~\cite{berg1990, Frymier1995, diluzio2005,dileonardo2011}. When bacteria swim in a fluid layer confined between two surfaces that are a few cell body lengths apart, the hydrodynamic torques generated by the interaction with the two surfaces combine~\cite{Mathijssen2016}. Theoretical analysis has shown that the two torques act in the same direction and thus additively on the bacterium, when one interface is more viscous and the other less viscous than the bacterial suspension, as in the case of liquid between a solid and a gaseous interface. In contrast, when both surfaces have viscosities higher than that of the bacterial suspension, as in the case of liquid between two solid surfaces, the two torques act in opposite directions on the bacterium and thus partially cancel each other. In both cases, the resulting net torque impacts motility by imposing an angular speed on the swimming bacterium, and the magnitude of the torque determines the radius of curvature of its trajectory~\cite{Mathijssen2016}.

Several fundamental results have been obtained on the effect of surface-induced hydrodynamic constraints on bacterial motility, using analytical models, numerical simulations~\cite{Olsen2024}, and experiments~\cite{Sipos2015, Liu2024}. First, analytical models have predicted a power-law dependence $R \propto h^{4}$ of the trajectory's radius of curvature $R$ on the bacterium--surface separation distance $h$~\cite{Mathijssen2016}. Second, models assuming trajectories with a constant curvature predict that the surface-induced torque reduces the effective diffusivity, which scales with the angular velocity $\omega'$ as $\omega'^{-2}$~\cite{PerezIpina2019,Olsen2024}. Third, experiments have demonstrated that the chemotactic response of bacteria can also be strongly altered in the vicinity of surfaces, with the chemotactic drift velocity decreasing to negligible values near solid boundaries~\cite{Grognot2021}, indicating that surface proximity affects not only the mechanical aspects of bacterial motion, but also their navigation abilities. However, a mechanistic understanding of how surface-induced torques impact bacterial chemotaxis has been lacking. 

To fill this gap, we develop a theoretical model that quantifies how the hydrodynamic torque induced by interactions with surfaces affects the chemotactic performance of bacteria. We derive an analytical expression for the full chemotactic drift velocity of bacteria that swim along curved trajectories. Our theory, which extends the result of Locsei and Pedley for run-and-tumble chemotaxis in shear flow, where cells rotate at a constant rate~\cite{Locsei2009}, shows that the drift along the gradient decreases as bacteria approach the surface, in good agreement with experimental observations~\cite{Grognot2021}. Beyond reproducing this experimentally observed effect, our theory reveals a further consequence of surface interactions: a transverse component of the chemotactic drift, perpendicular to the gradient, which deflects the drift by an angle that grows with the rotation rate. Under realistic conditions this deflection can exceed $90^\circ$, so that the drift points down the gradient and bacteria perform negative chemotaxis even toward an attractant, a reversal similar to that previously predicted for cells rotated by shear~\cite{Locsei2009}. Population-averaged measurements of chemotaxis typically resolve only the drift along the gradient~\cite{Grognot2021}. A lateral drift has so far been reported only for \textit{E.~coli} escaping a chemorepellent near a solid surface~\cite{Braham2024}, consistent with our predictions, and a systematic experimental test of the transverse component is still lacking. Our results highlight the need to account for geometric confinement and hydrodynamic surface interactions when assessing the ecological and fitness consequences of bacterial chemotaxis.
\begin{figure}[t]
		\centering
\def\svgwidth{0.55\textwidth}
\import{./Pictures_latex/Figure_1/}{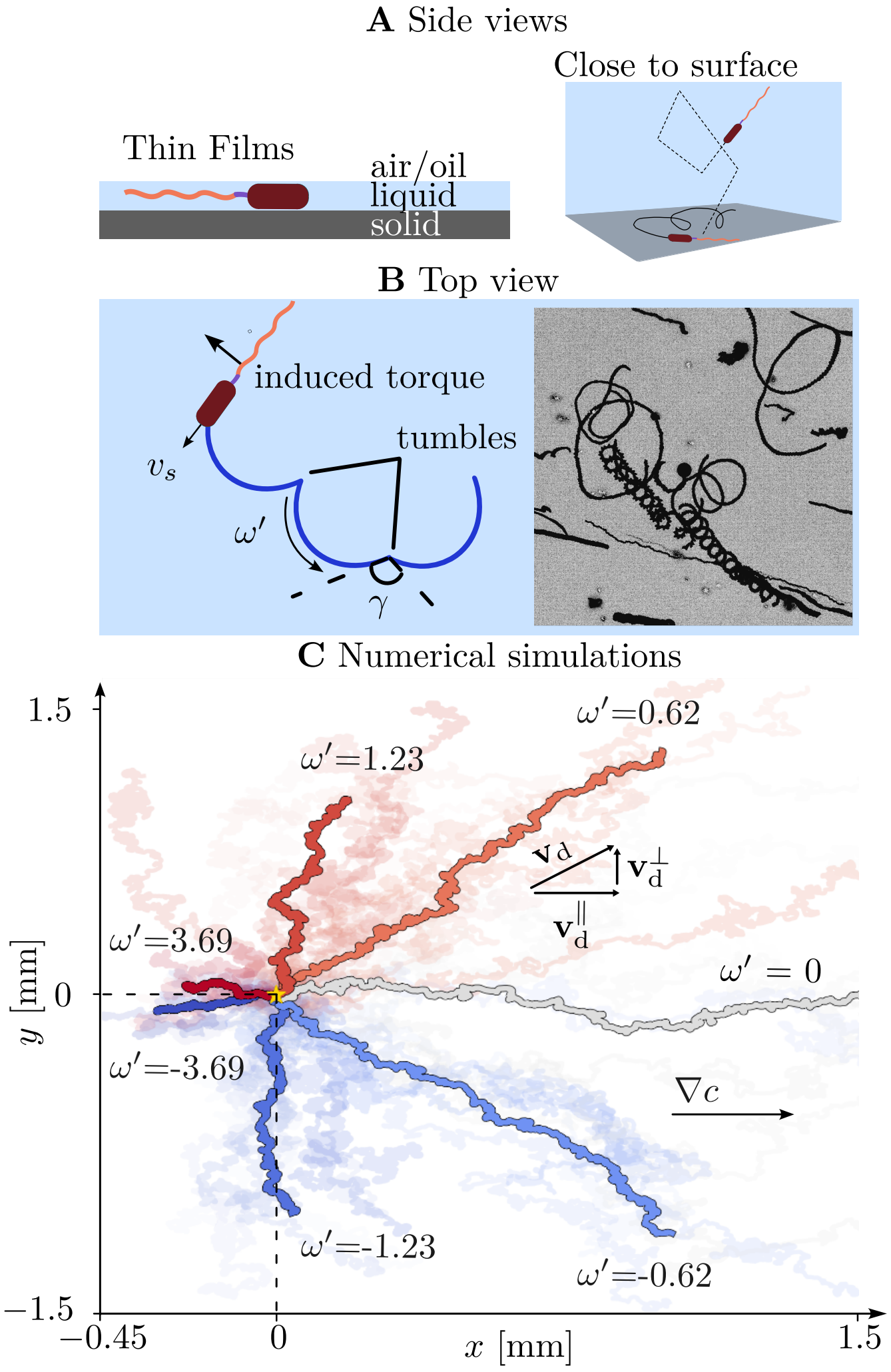}
\caption{ A) Schematic views of a bacterium swimming close to surfaces under conditions inducing curved trajectories. B) Schematic top view of a bacterial trajectory, with $v_\mathrm{{s}}$ the swimming speed, $\gamma$ the tumbling angle and $\omega'$ the angular speed. Inset: experimental trajectories of bacteria close to a liquid--air interface. C) Trajectories from numerical simulations. For each angular speed $\omega'$, the figure shows $n=25$ individual realizations (displayed in faint colours), together with the corresponding mean trajectory computed over \textit{N} = 100 realizations. Note the negative drift for $\omega' = \pm 3.69$ s$^{-1}$. Here, parameters are $\lambda = 1.33\,$s$^{-1}$,  $\alpha = 0$, $\|\nabla c\| = 0.02$ $\upmu$M $\upmu$m$^{-1}$, $v_\mathrm{{s}} = 12.3\:\upmu$m s$^{-1}$,  $D_\mathrm{{r}} = 0$ rad$^2$ s$^{-1}$, $\chi = 4$ s$^{-1}$ and $\beta=10$ $\upmu$M$^{-1}$. All parameters are kept fixed for all results presented unless stated otherwise.}
		\label{fig:fig_scheme}
	\end{figure}

\section*{\label{sec:sec_2_results}Results}

To assess the impact on chemotaxis of the hydrodynamic torque induced by nearby interfaces, we compute the chemotactic drift velocity for a bacterium performing run-and-tumble motility with curved runs. For mathematical tractability, we simplify the dynamics by modelling the effect of the hydrodynamic torque as inducing a constant angular velocity $\omega'$ that acts during the run phases. We restrict the dynamics to two dimensions, as the torque-induced reorientation determines in-plane rotations, while out-of-plane dynamics are unaffected.  
  
\subsection*{Chemotactic drift velocity for run-and-tumble motility with curved runs}

We consider a swimmer moving with run-and-tumble motility in a 2D $(x,y)$ plane (Fig.~\ref{fig:fig_scheme}), swimming at constant speed $v_\mathrm{{s}}$ along curved trajectories with constant angular speed $\omega'$. The dynamics are given by~\cite{Olsen2024}
\begin{subequations}
\label{eq:dynamics2D}
	\begin{align}
    \ve v (t) &= v_\mathrm{{s}} [\cos\theta(t), \sin\theta(t)]\:,
\label{eq:dynamics_2D_pos}\\
    \dot{\theta}(t) &= \omega' + \sum_{n} \gamma_n \:\delta(t-t_n) + \sqrt{2 D_\mathrm{{r}}}\:\eta(t)
\label{eq:dynamics_2D_theta}\:,
\end{align}
\label{eq:dynamics_2D}
\end{subequations}
where $\theta$ is the orientation of the bacterium with respect to the $x$ axis. The orientation dynamics,~\eqref{eq:dynamics_2D_theta}, arise from the combination of rotational diffusion with coefficient $D_\mathrm{{r}}$ ($\eta$ denotes Gaussian noise with zero mean and unit variance) and discrete tumble events that induce abrupt changes in swimming direction. Subsequent tumbles produce reorientations with angles $\{\gamma_1,\dots,\gamma_n\}$ between the new and previous orientations, with $n$ the number of tumbles along a given trajectory. For any tumble, we assume $\gamma$ to be a random variable following a given distribution $s(\gamma)$ over the finite domain $\gamma \in [-\pi, \pi)$, constant over time~\cite{Locsei2007}. The tumbles occur at discrete times $t_\mathrm{{n}}$ generated by a Poisson process with rate $\lambda$ (exponentially distributed waiting times)~\cite{Berg2004, berg1972}, so that the probability of tumbling in the time interval $dt$ is $\lambda\: dt$. We do not account for any modification of the tumbling rate distribution near the surface~\cite{Molaei2014, Junot2022} or for swimming direction reversals upon surface contact~\cite{cisneros2006}, but these processes can also be incorporated in the model. In what follows, we write $\alpha = \braket{\cos\gamma}$, the mean cosine of the tumbling angle.

To determine the chemotactic drift velocity, we first need to compute the orientation autocorrelation function associated with the dynamics in~\eqref{eq:dynamics_2D}~\cite{Locsei2007, Pankratova2018}, which quantifies the persistence of the bacterium’s swimming direction over time. When reorientations are caused purely by rotational diffusion with coefficient $D_\mathrm{{r}}$, the orientation autocorrelation decays exponentially with characteristic time $\tau = ((d-1) D_\mathrm{{r}})^{-1}$, where $d$ is the number of spatial dimensions  of the dynamics~\cite{Taktikos2013}, here $d=2$. When tumbles are included, the orientation autocorrelation function between times $t$ and $t'$, $C(t'-t)$, can be derived from the probability distribution $p(\theta, t)$ of the orientations of the bacterium (\textit{Supplementary Information} Sec.~\ref{sec:fokker_plank_solution}; ~\cite{Olsen2024}), which yields 
\begin{equation}
C(t'-t) = \frac{e^{-\upmu(t'-t)} + e^{-\upmu^*(t'-t)}}{2}\:,
\label{eq:angle_correlation}
\end{equation}
where $
\upmu = D_\mathrm{{r}} - i \omega' +\lambda (1 - 2 \pi \tilde{s}_1)$ and $\upmu^*$ is its complex conjugate; $\tilde{s}_1$ is the first mode of the Fourier transform of $s(\gamma)$. As in~\cite{Olsen2024}, we define 
\begin{align}\begin{split}
\omega &= \omega' + \lambda\int_{-\pi}^{\pi}d\gamma \:s(\gamma)\sin(\gamma)\:,
\label{eq:effective_parameters}
\end{split}\end{align}
\noindent which is the effective angular speed, resulting from the sum of the hydrodynamically imposed angular speed $\omega'$ and the asymmetric component of the tumbling distribution $s(\gamma)$. 

We now make use of the real part  of~\eqref{eq:angle_correlation} to compute the chemotactic drift velocity. As in previous work~\cite{deGennes1977, Locsei2007}, we model chemotaxis  as an active modulation of the tumbling rate $\lambda$, dependent on the chemoattractant concentration history experienced by the bacterium~\cite{deGennes1977,Locsei2007}. The instantaneous tumble rate varies in time as 
\begin{equation}
    \lambda_\mathrm{{t}}(t) = \lambda (1 - \Delta(t))\:,
    \label{eq:tumble_rate_time}
\end{equation}
where $\lambda$ is the tumbling rate in the absence of chemotaxis and the tumbling rate change
\begin{equation}
    \Delta(t) = \int_{-\infty}^t c(t') S(t-t') dt'
    \label{eq:fractional_lambda}
\end{equation}
is a function of the chemoattractant concentration $c$ experienced by the bacterium and of the bacterium's chemotactic response function $S$ (i.e., how the bacterium converts past changes in concentration into a modulation of its tumbling rate~\cite{CelaniVergassola2010, Locsei2007, deGennes1977}). Overall, the tumbling rate regulation is a  time-dependent process with memory~\cite{deGennes1977,Locsei2007}.

Following Locsei~\cite{Locsei2007}, we compute the chemotactic kernel of the tumbling rate modulation (\textit{Supplementary Information} Sec.~\ref{sec:chemotaxis_calculation}) assuming a simple form for the response function $S(t -t') \propto \delta(t-t')$ in the limit of \lq{}weak chemotaxis\rq{}, i.e., for small changes in the tumbling rate, $\Delta(t) \ll 1$. The chemotactic kernel $k$ characterises the temporal memory of the bacterial sensory system, determining how past changes in chemoattractant concentration contribute to the present adaptation of swimming behaviour. The full expression for the drift velocity is lengthy and is given in \textit{Supplementary Information} (see Sec.~\ref{sec:drift_alpha_omega}). Below we first consider selected cases where the expression simplifies and becomes insightful.  

For $\alpha = 0$ (i.e., the reorientation directions after a tumble are uniformly distributed) and $D_\mathrm{{r}} = 0$ (i.e., neglecting rotational diffusion), the kernel reduces to
\begin{equation}
\begin{split}
&k^{\parallel}(t) 
=\\&  \frac{ \|\nabla c\| v_\mathrm{{s}}^2 \lambda e^{-\lambda t} \Big[(\lambda^2 - \omega^2)\cos(\omega t) 
- 2 \lambda \omega \sin(\omega t) \Big]}{2 (\lambda^2 + \omega^2)^2} \:.
\end{split}
\label{eq:kernel_rotation_drift_speed}
\end{equation}
This expression represents the chemotactic Green's function for a bacterium performing run-and-tumble motility in 2D and allows one to compute the drift velocity along the gradient (see~\eqref{eq:drift_speed_definition}). 

In the limit of negligible torque (i.e., setting $\omega \to 0$), relaxing hypotheses on uniform reorientation and negligible rotational diffusion, we recover the kernel expression for run-and-tumble motility in the absence of a hydrodynamic torque in 2D from Locsei~\cite{Locsei2007}, namely
\begin{equation}
\begin{split}
&k^{\parallel}(t) =\\& \frac{\|\nabla c\| v_\mathrm{{s}}^2\lambda e^{-(\lambda + D_\mathrm{{r}})t}(1-\alpha)[(\lambda + D_\mathrm{{r}})e^{\lambda \alpha t} - \lambda \alpha ]}{2(\lambda + D_\mathrm{{r}})[\lambda(1-\alpha)+D_\mathrm{{r}}]^2}\:.  
\end{split}
    \label{eq:kernel_locsei}
\end{equation}

By setting $\omega = 0$, $\alpha =0$ and $D_{\mathrm{r}} = 0$, \eqref{eq:kernel_locsei} reduces to the de Gennes chemotactic kernel for run-and-tumble motility in a bulk fluid ~\cite{deGennes1977}
\begin{equation}
k^{\parallel}(t) = \|\nabla c\| v_\mathrm{{s}}^2 \frac{ e^{- \lambda t}}{2 \lambda}\:.
    \label{eq:kernel_de_gennes}
\end{equation}
This formulation differs from de Gennes's 3D result by a factor $3/2$ because we consider 2D motion.

We now compute the chemotactic drift velocity for a general chemotactic response function $S$ as
\begin{equation}
    v_{\mathrm{{d}}}^{\parallel} = \int_0^{\infty} dt S(t) k^{\parallel}(t)\:.
    \label{eq:drift_speed_definition}
\end{equation}
The experimentally measured chemotactic response function $S$ of \textit{E. coli}~\cite{segall1986} has a characteristic biphasic form that captures both the cell sensitivity to recent changes in chemoattractant concentration and its adaptation to past signals, and can be written as~\cite{CelaniVergassola2010}
\begin{equation}
\label{eq:chemo_response_function}
S(t) = \beta  \chi  e^{-\chi t} \left( \chi t - \frac{(\chi t)^2}{2} \right)\:,
\end{equation}
where $\chi$ is the bacterium's chemotactic \lq{}memory\rq{} and $\beta$ is the chemotactic response strength. The full expression for the chemotactic drift velocity is reported in Sec.~\ref{sec:drift_alpha_omega}. Assuming $\alpha = 0$---the limit of isotropic reorientation---and $D_\mathrm{{r}} = 0$, the expression reduces to
\begin{equation}
v_{\mathrm{{d}}}^{\parallel}= \beta \|\nabla c\|  v_\mathrm{{s}}^2   \chi^2 \lambda
\frac{ \Big[ 
\lambda (\lambda + \chi)^3 + \omega^4 - 3 (\lambda + \chi)(2 \lambda + \chi)  \omega^2  
\Big]
}{
2  (\lambda^2 + \omega^2)  \big( (\lambda + \chi)^2 + \omega^2 \big)^3
}
\:.
\label{eq:drift_speed_parallel}
\end{equation}

\begin{figure}[t]
   \centering
 \def\svgwidth{0.65\textwidth}
	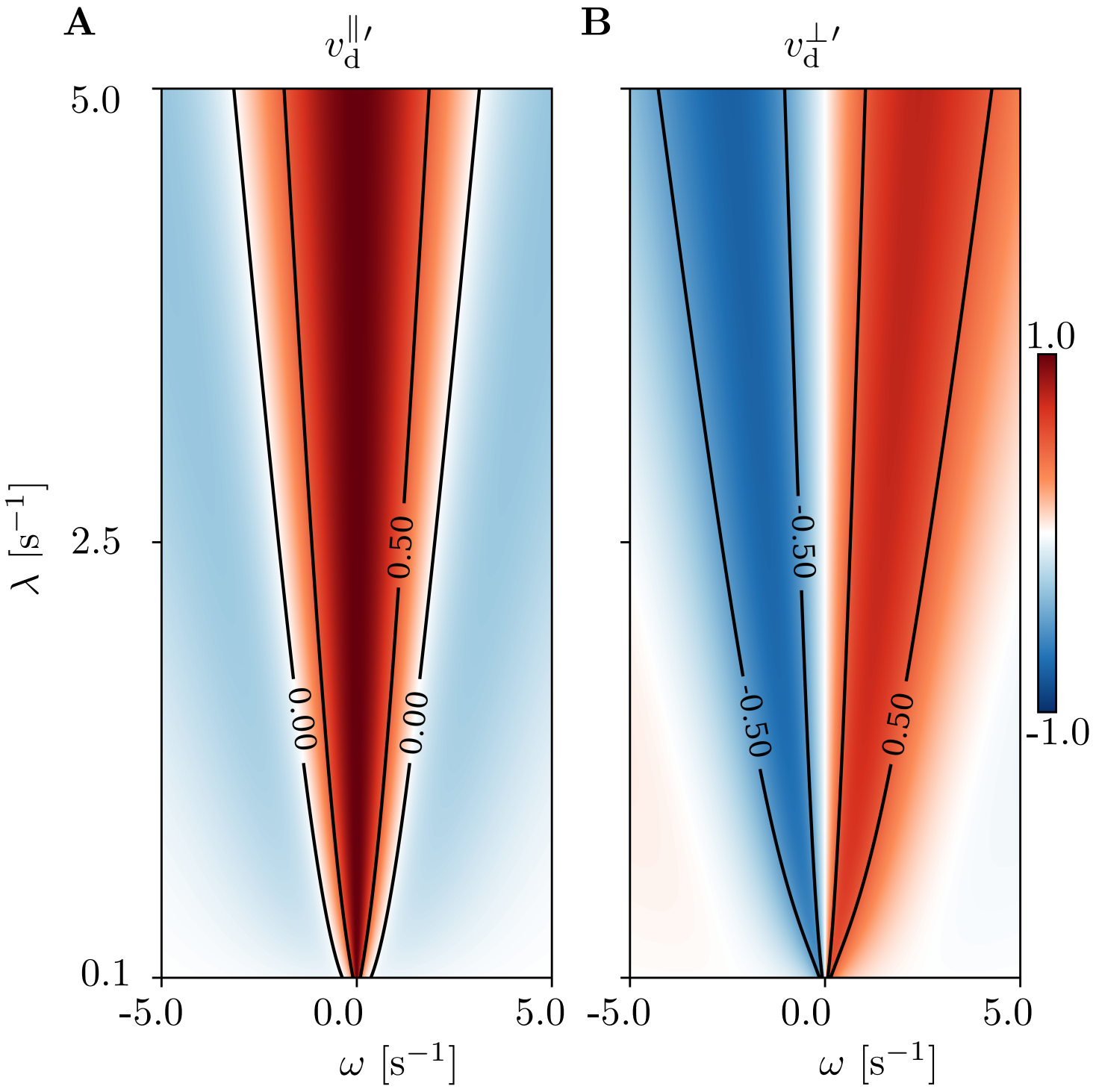
        \caption{Chemotactic drift velocity  as a function of the angular speed $\omega$ and the tumbling rate $\lambda$, for the drift velocity \emph{parallel} to the gradient, $v_{\mathrm{{d}}}^{\parallel}$ (A;~\eqref{eq:drift_speed_parallel} ) and  \emph{orthogonal} to the gradient, $v_{\mathrm{{d}}}^{\perp}$ (B;~\eqref{eq:drift_speed_ortho}), for $\alpha = 0$ and $D_\mathrm{{r}} = 0$. Values have been rescaled by the drift velocity $v_{\mathrm{{d}}}^{\parallel}$ in the limit of $\omega = 0$, so that: $v_{\mathrm{{d}}}^{\parallel\prime} = v_{\mathrm{{d}}}^{\parallel}/ v_{\mathrm{{d}}}^{\parallel} (\omega = 0)$ and $v_{\mathrm{{d}}}^{\perp\prime} = v_{\mathrm{{d}}}^{\perp} / v_{\mathrm{{d}}}^{\parallel} (\omega = 0)$.}
        \label{fig:VdriftComp}
\end{figure}

\subsection*{Obliquotaxis: deflection of the chemotactic drift velocity from the gradient direction}
The effective angular velocity $\omega$ introduces a component of the drift along $y$, orthogonal to the chemoattractant gradient direction. We refer to this effect as \lq{}obliquotaxis\rq{}: cells are on average moving obliquely to the gradient, as opposed to along it. We compute the chemotactic drift velocity in the direction $\ve y$ orthogonal to the chemoattractant gradient by considering the imaginary part of the correlation function in~\eqref{eq:angle_correlation}.
The orthogonal drift kernel is given by
\begin{equation}
\begin{split}
&k^{\perp}(t) =\\& \frac{ \|\nabla c\| \lambda v_\mathrm{{s}}^2 e^{-\lambda t} \Big( 2 \lambda \omega \cos(\omega\: t) + (\lambda^2 - \omega^2)\sin(\omega\: t) \Big)}{2 (\lambda^2 + \omega^2)^2}\:.
\end{split}
\label{eq:kernel_rotation_drift_speed_ortho}
\end{equation}
From this result, we compute the chemotactic drift velocity $v_{\mathrm{{d}}}^{\perp}$ along $\ve y$ as 
\begin{equation}
v_{\mathrm{{d}}}^{\perp}=
\beta \|\nabla c\|  v_\mathrm{{s}}^2   \chi^2 \lambda\frac{ \omega \Big[ (\lambda + \chi)^2 (4 \lambda + \chi) - (4 \lambda + 3 \chi)  \omega^2 \Big]
}{
2  (\lambda^2 + \omega^2)  \big( (\lambda + \chi)^2 + \omega^2 \big)^3
}\:.
\label{eq:drift_speed_ortho}
\end{equation}
Due to the presence of this drift velocity orthogonal to the gradient direction, bacteria swimming under the effect of a hydrodynamic torque drift along a direction that is deflected from the direction of the chemical gradient (see Fig.~\ref{fig:fig_scheme}). The cosine of the deflection angle of the drift velocity from the gradient direction $x$ can be quantified as 
\begin{equation}
\begin{split}
  \Psi &= \frac{\braket{v_{\mathrm{{d}}}^{{\parallel}}}}{\sqrt{\braket{v_{\mathrm{{d}}}^{{\parallel}}}^2 + \braket{v_{\mathrm{{d}}}^{{\perp}}}^2}}\:.  
\end{split}
\label{eq:drift_theta}
\end{equation}
Interestingly, this expression is independent of the swimming speed $v_\mathrm{{s}}$, the concentration gradient intensity $\|\nabla c\|$ and the bacterial chemotactic strength $\beta$. Instead, it is a function of the bacterium's memory $\chi$ and tumbling frequency $\lambda$, as well as the magnitude of the effective angular speed $\omega$. 

The calculation presented here applies to a bacterium performing \lq{}run-and-tumble\rq{} motility. An analogous calculation can be performed to derive the chemotactic drift velocities for a bacterium performing \lq{}run-reverse\rq{} or \lq{}run-reverse-flick\rq{} motility: results are provided for both cases as \textit{Supplementary Information}.

\subsection*{Surfaces can induce a negative chemotactic drift velocity}

The magnitude of the chemotactic drift velocity components parallel and orthogonal to the chemical gradient, namely $v_{\mathrm{{d}}}^{\parallel}$ in~\eqref{eq:drift_speed_parallel} and $v_{\mathrm{{d}}}^{\perp}$ in~\eqref{eq:drift_speed_ortho}, scales with the magnitude of the chemical gradient $\|\nabla c\|$. Both components $v_{\mathrm{{d}}}^{\parallel}$ and $v_{\mathrm{{d}}}^{\perp}$ are functions of species-specific traits: the chemotactic strength $\beta$, the square of the swimming speed $v_\mathrm{{s}}$ and the chemotactic memory $\chi$. In the following, we investigate the dependence on rotational dynamic parameters, including tumbling frequency $\lambda$, hydrodynamically induced angular speed $\omega$, the Brownian rotational diffusivity $D_\mathrm{{r}}$, and tumbling orientation distribution 
$\alpha$, since rotational dynamics govern the chemotactic drift velocity.

We focus first on the impact of the tumbling rate $\lambda$ and the effective angular speed $\omega$ on the drift velocity, both parallel to the gradient ($\ve x$) and orthogonal to it ($\ve y$) (Fig.~\ref{fig:VdriftComp}; \textit{Supplementary Information}). We assume $\alpha = 0$ and $D_\mathrm{{r}} = 0$. First, we observe that in the limit of vanishing angular speed ($\omega \to 0$), the drift velocity along the gradient, $v_{\mathrm{{d}}}^{\parallel}$, is maximal and the orthogonal drift $v_{\mathrm{{d}}}^{\perp}$ vanishes. In this regime, $v_{\mathrm{{d}}}^{\parallel}$ is always positive and $v_{\mathrm{{d}}}^{\parallel} \sim (\lambda +\chi)^{-3}$: the magnitude of the drift is dominated by the tumbling rate $\lambda$ and the chemotactic memory $\chi$, with higher tumbling rate and longer chemotactic memory both strongly suppressing the chemotactic drift (negative third power dependence). 

We now quantify the perpendicular component of the drift, $v_{\mathrm{d}}^{\perp}$, emerging when the bacterium experiences a non-zero effective angular velocity ($|\omega|>0$), as described in~\eqref{eq:drift_speed_ortho}. The orthogonal drift $v_{\mathrm{{d}}}^{\perp}$ varies non-monotonically with $\omega$ and changes sign: for any given value of $\lambda$, the sign of $v_{\mathrm{{d}}}^{\perp}$ flips as $\omega$ varies (Fig.~\ref{fig:VdriftComp}B). Noteworthy is the presence of a region in parameter space in which the drift velocity along the gradient is negative, $v_{\mathrm{{d}}}^{\parallel} <0$: bacteria swim against the direction of a chemoattractant gradient, due to the effect of the surface-induced torque (Fig.~\ref{fig:VdriftComp}A). This behaviour can be understood by examining~\eqref{eq:drift_speed_parallel}. The denominator of the drift velocity $v_{\mathrm{{d}}}^{\parallel}$ is strictly positive. The numerator, instead, has three competing terms: two positive terms, $\lambda (\lambda + \chi)^3$ and $\omega^4$, and a negative one, $-3 (\lambda + \chi)(2 \lambda + \chi)\, \omega^2$.  The first term scales strongly with the chemotactic memory $\chi$ and the tumbling rate $\lambda$ and encodes the alignment mechanism associated with standard chemotaxis. The second and third terms arise from the interplay between chemotaxis and the surface-induced hydrodynamic torque. The third term encodes the chemotactic suppression induced by the hydrodynamic torque. The relative magnitude of the positive and negative contributions determines whether the drift is in the gradient direction (positive drift) or opposite to it (negative drift). The competition between these mechanisms leads to a non-monotonic dependence of $v_{\mathrm{d}}^{\parallel}$ on $\omega$, with the drift changing sign as the angular speed increases, for any given value of $\lambda$ (Fig.~\ref{fig:VdriftComp}A). Interestingly, increasing the tumbling rate shifts the emergence of negative chemotaxis towards larger angular speeds. Bacteria with higher tumbling rates can sustain positive chemotactic drift even in the presence of stronger hydrodynamic torques. 

Finally, in the limit of very large angular speeds ($|\omega|\to\infty$), both components of the chemotactic drift vanish. In this regime, rapid deterministic rotation dominates over stochastic reorientation, confining bacterial trajectories to increasingly tight circular orbits. The resulting rapid averaging of the swimming direction prevents the bacterium from achieving any net displacement along either the parallel or perpendicular directions, suppressing chemotactic drift.

\begin{figure}[t]
   \centering
 \def\svgwidth{0.65\textwidth}
	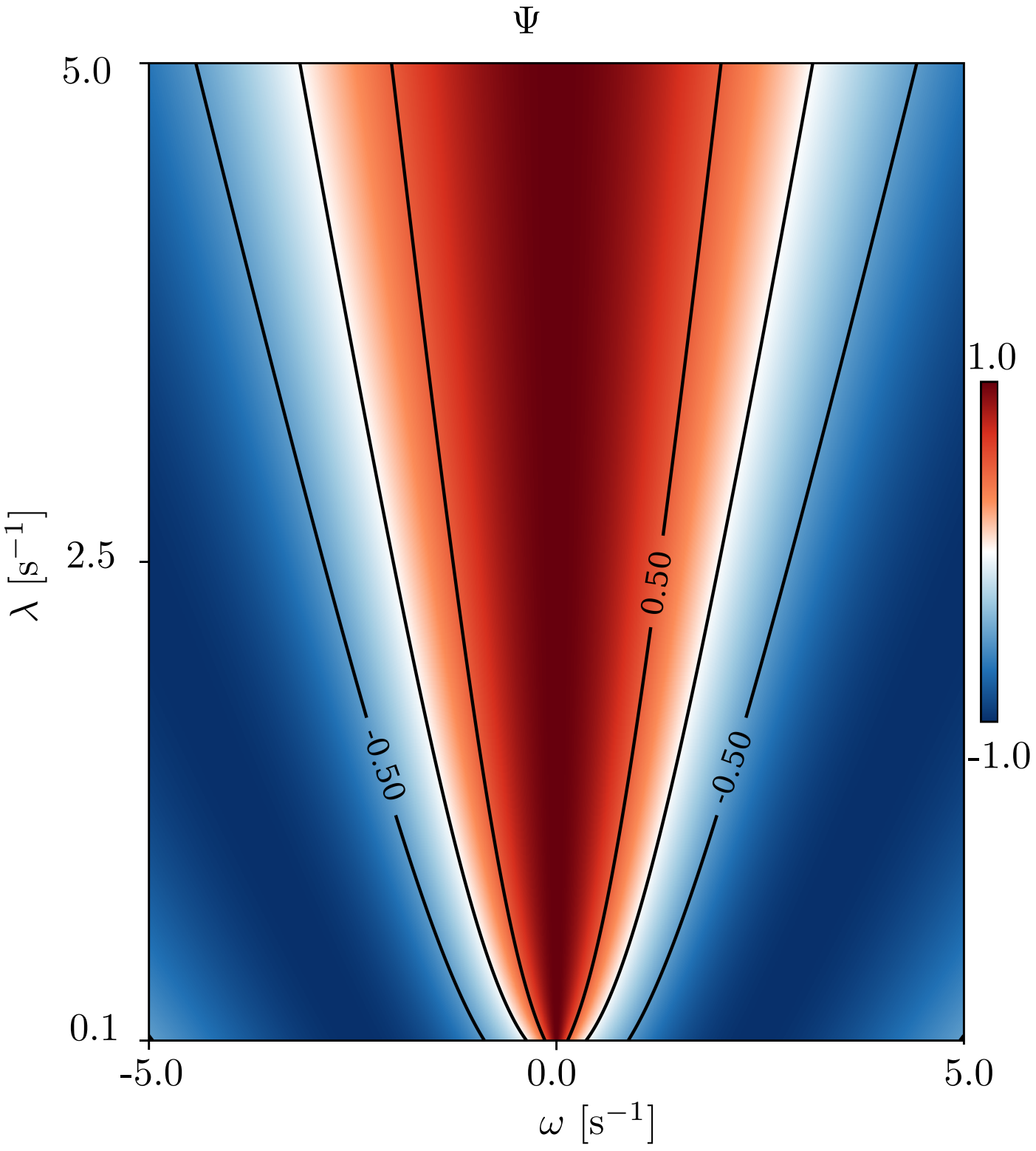
\caption{Cosine of the deflection angle of the chemotactic drift, $\Psi$, relative to the gradient direction, as a function of the tumbling rate $\lambda$ and angular speed $\omega$ (\eqref{eq:drift_theta}).}
    \label{fig:theta_drift}
\end{figure}

\begin{figure}[t]
		\centering
\def\svgwidth{\textwidth}
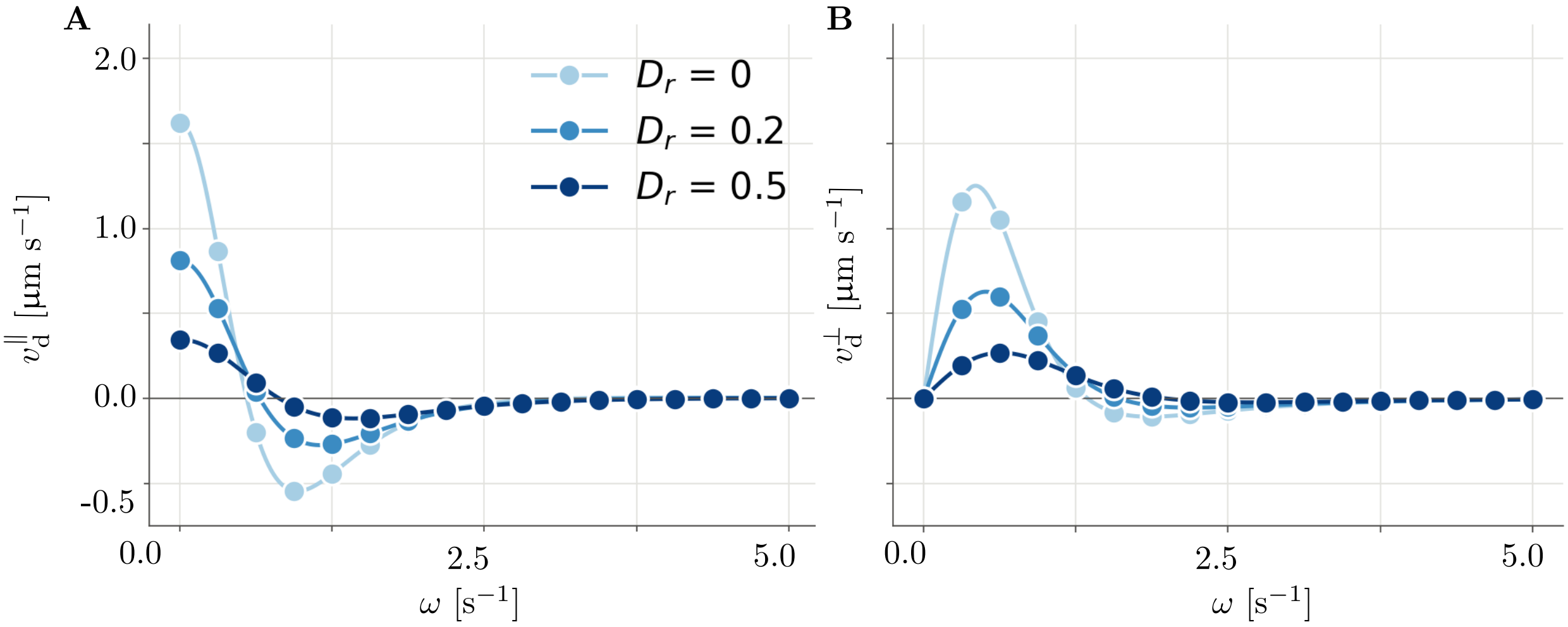
\caption{Chemotactic drift velocity  as a function of the angular speed $\omega$, for different rotational diffusion coefficients $D_\mathrm{{r}}$, for the drift velocity \emph{parallel} to the gradient, $v_{\mathrm{{d}}}^{\parallel}$ (A;~\eqref{eq:VdriftDrAlphaOmegaParal} ) and  \emph{orthogonal} to the gradient, $v_{\mathrm{{d}}}^{\perp}$ (B; Eq. \ref{eq:VdriftDrAlphaOmegaOrto}). Here, parameters chosen are $\lambda = 1.33\,$s$^{-1}$,  $\alpha = 0.33$, $v_\mathrm{{s}} = 12.3\:\upmu$m s$^{-1}$,  $D_\mathrm{{r}} = 0$ rad$^2$ s$^{-1}$, $\chi = 4$ s$^{-1}$, $\beta = 10$ $\upmu$M$^{-1}$.}
\label{fig:VdriftDrOneLine}
\end{figure}

We next investigated how bacterial rotational dynamics, characterized by the reorientation persistence parameter $\alpha$ and the rotational diffusion coefficient $D_{\mathrm{r}}$, affect the chemotactic drift velocity. Throughout this analysis, $\lambda$ is fixed at $1.33$ s$^{-1}$. We first consider the impact of rotational diffusion $D_{\mathrm{r}}$.  We find that increasing $D_{\mathrm{r}}$ primarily reduces the magnitude of both drift components (see Fig.~\ref{fig:VdriftDrOneLine}A,B). This trend is observed across all values of the angular velocity $\omega$, indicating that rotational diffusion generally suppresses chemotactic drift, independently of the rotational dynamics imposed by the presence of surfaces. 

\begin{figure}[h]
   \centering
 \def\svgwidth{0.65\textwidth}
	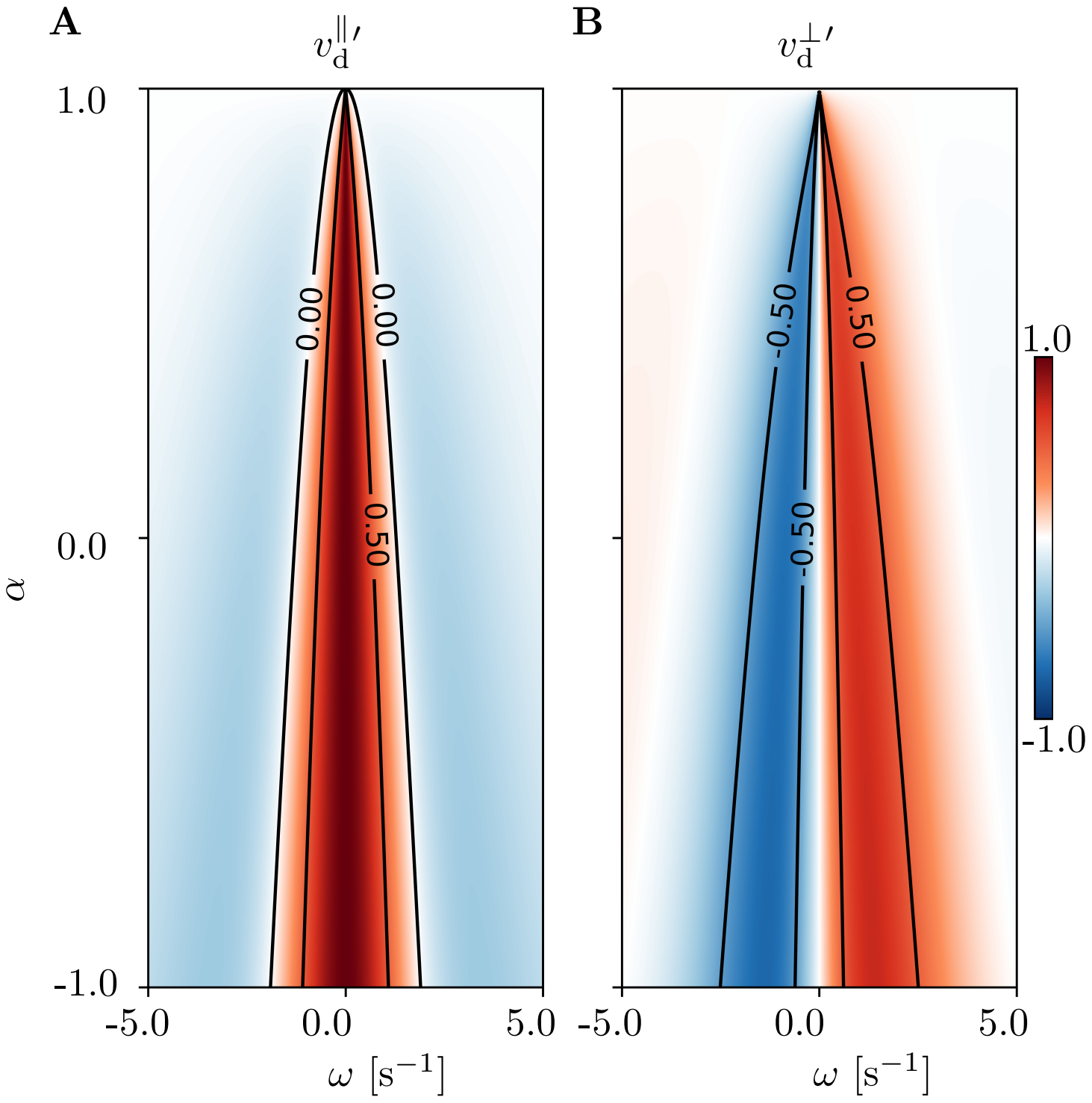
        \caption{Chemotactic drift velocity  as a function of the angular speed $\omega$, persistence parameter $\alpha$, for the drift velocity parallel to the gradient, $v_{\mathrm{{d}}}^{\parallel}$ (A;~\eqref{eq:VdriftDrAlphaOmegaParal} ) and  orthogonal to the gradient, $v_{\mathrm{{d}}}^{\perp}$ (B;~\eqref{eq:VdriftDrAlphaOmegaOrto}), for $\lambda = 1.33$ s$^{-1}$ and $D_\mathrm{{r}} = 0$. Values have been rescaled by the drift velocity $v_{\mathrm{{d}}}^{\parallel}$ in the limit of $\omega = 0$, so that: $v_{\mathrm{{d}}}' = v_{\mathrm{{d}}} / v_{\mathrm{{d}}}^{\parallel} (\omega = 0)$.}
        \label{fig:VdriftAlphaOmega}
\end{figure}

The impact of the persistence parameter $\alpha$ depends on the angular speed $\omega$. For $\omega=0$, the drift component parallel to the gradient is highest at the largest value of $\alpha$ considered (Fig.~\ref{fig:VdriftAlphaOmega}A): greater persistence promotes chemotactic drift when no angular velocity is imposed. Conversely, for non-zero values of $\omega$, the parallel drift increases as orientational persistence decreases. Thus, bacteria with lower swimming persistence can achieve higher chemotactic drift velocities in the presence of surface-induced rotation. For each value of $\omega$, the drift component perpendicular to the chemical gradient exhibits a maximum at a given $\alpha$ value. This indicates that the orientational persistence associated with enhanced transverse migration depends on the hydrodynamically induced angular velocity. The optimal swimming persistence for generating transverse drift is not universal, but is determined by the interplay between intrinsic bacterial reorientation and hydrodynamically imposed rotation.

In conclusion, we have shown that the hydrodynamic torque exerted by nearby surfaces impacts the chemotactic drift of bacteria without any change in their sensing or response. We found that a constant rotation rate $\omega$ both reduces the magnitude of the drift and rotates it away from the gradient, by an angle set by the rotation rate relative to the decorrelation rate of the swimming direction, and to the bacterial response rate $\chi$. This deflection generates a transverse drift comparable in magnitude to the drift along the gradient, a component that previous models of chemotaxis did not include. When the deflection exceeds $\pi/2$, the drift points down the gradient and bacteria migrate away from an attractant or towards toxins. Because the rotation rate depends on the distance from the wall and on the physico-chemical properties of the surface~\cite{Mathijssen2016}, these effects are strongest close to surfaces. Averaged over the cells distributed across a channel, surface-induced rotation reduces the drift along the gradient, consistent with height-resolved measurements~\cite{Grognot2021}. The effect of the hydrodynamic torque on the drift also depends on the motility phenotype. The persistence of the swimming direction, which enhances chemotaxis in bulk, makes bacteria more susceptible to the deflection. Consequently, the same hydrodynamic conditions, characterized by the same $\omega$, can produce drift up or down the gradient depending on the intrinsic tumbling rate $\lambda$ of the bacterium. These results highlight the importance of distinguishing intrinsic biological regulation from emergent transport properties arising from confinement and hydrodynamic interactions. Interpreting chemotaxis near surfaces, and its ecological consequences, therefore requires considering both the bacterial phenotype and the physical environment.


%

\section*{Applications}

We now quantify the impact of a surface-induced hydrodynamic torque on single-cell chemotaxis in two configurations: a thin channel bounded by two solid walls and a thin liquid film bounded by a solid wall and a gas–liquid interface. Because hydrodynamic interactions depend on the viscosity ratio between the bounding material and the bacterial suspension~\cite{Mathijssen2016, Lauga2006, LopezLauga2014}, these configurations capture a broad range of environments relevant to bacterial navigation near surfaces.

\subsubsection*{Chemotaxis in a thin channel}

As a first example, we assess the impact of the surface-induced hydrodynamic torque on the chemotactic drift of bacteria swimming in a fluid confined by two planar solid surfaces. Specifically, we consider a straight channel of height $H$ in the $z$ direction, whose width along $y$ is large enough to have a negligible effect on bacterial motion. In the longitudinal direction, $x$, a constant concentration gradient $\|\nabla c\| = \partial c/\partial x$ drives bacterial chemotaxis. 
Theoretical models~\cite{Mathijssen2016, Berke2008} have shown that the angular velocity $\omega$ induced by hydrodynamic interactions on a bacterium swimming within a confining channel depends strongly on the distance $h$ from each surface, scaling as $\omega(h) \propto h^{-4}$, and is also a function of the bacterium's aspect ratio $\delta$  through the Bretherton shape parameter $G=\frac{\delta^2-1}{\delta^2+1}$, which ranges from $0$ for a sphere to $1$ for an infinitely slender rod (\eqref{eq:torque_h__sls},~\cite{Bretherton1962, Mathijssen2016}). In a channel of height $H$, the contributions of the two confining surfaces combine to induce an angular velocity~\cite{Mathijssen2016}
\begin{equation}
\omega(h) \propto\left(
\frac{1-G}{h^4}
-
\frac{1-G}{(H-h)^4}
\right)\:.
\label{eq:torque_h__sls}
\end{equation}

\begin{figure}[h!]
     \centering
 \def\svgwidth{\textwidth}
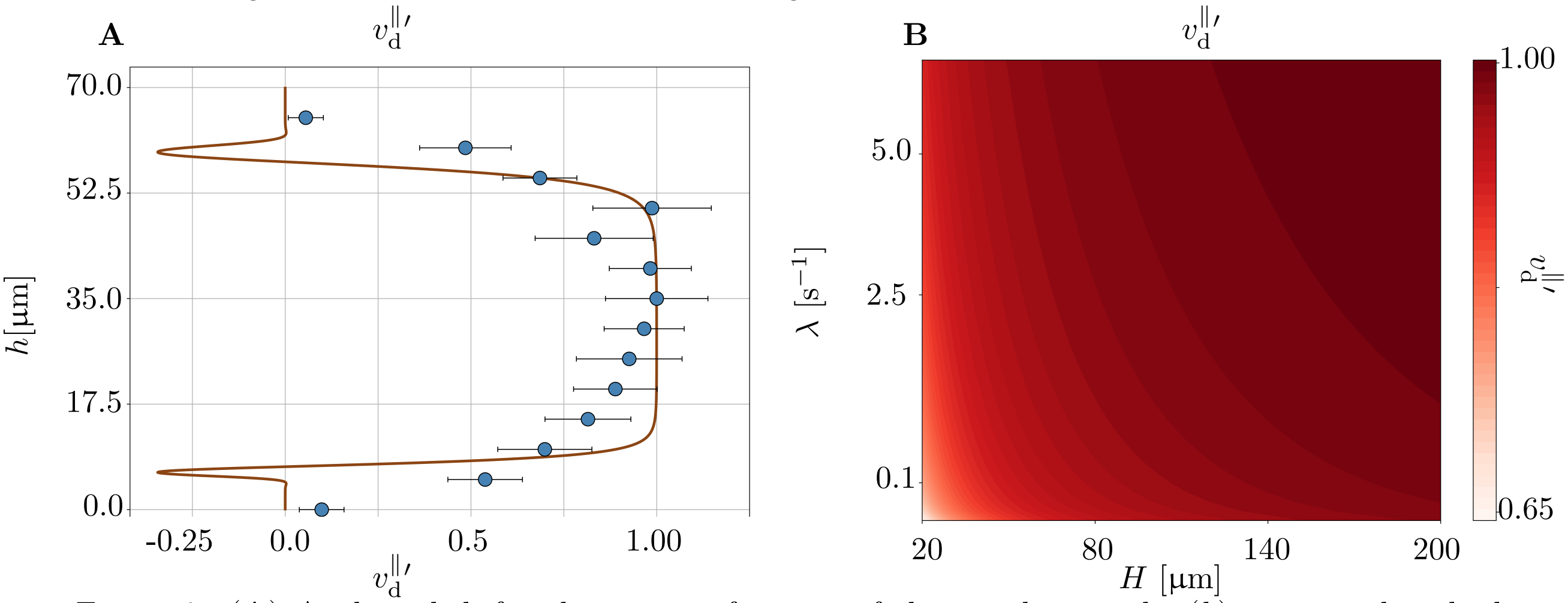 
\caption{(\textbf{A}) Analytical drift velocity as a function of the angular speed $\omega(h)$, compared with the experimental data from Grognot et al.~\cite{Grognot2021}. In this experiment, the channel depth is fixed to $H= 70\,\upmu$m, the mean bacterial tumbling rate is $\lambda=1.33$ s$^{-1}$, the bacterium aspect ratio is $\delta =3$ and the bacterium memory is $\chi = 4$ s$^{-1}$. (\textbf{B}) Population-averaged chemotactic drift velocity $\braket{v_{\mathrm{{d}}}^{\parallel}}$~(\eqref{eq:drift_channel_3D}) for a population of bacteria swimming in a liquid layer confined between solid-solid surfaces, as a function of the thickness of the liquid layer $H$---the distance between surfaces---and the tumbling rate $\lambda$. The values of the drift are calculated for bacteria performing run-and-tumble motility with uniform reorientation angle $\alpha =0$, no rotational diffusion $D_{\mathrm{r}} = 0$, subject to torque induced by hydrodynamic interactions with the surfaces estimated according to \eqref{eq:torque_h__sls}. Values are normalized by the maximum drift value, obtained for $\omega=0$, to remove the dependence of the absolute drift magnitude on the bacterial motility parameters.}
    \label{fig:drift_in_channel}
\end{figure}

\noindent This result, combined with our prediction of the drift velocity as a function of the angular velocity $\omega$,~\eqref{eq:drift_speed_parallel}, allows us to quantify the chemotactic drift velocity of a bacterium as a function of its vertical position in the channel. Here we perform this quantification and compare our results with the experiments from Grognot et al.~\cite{Grognot2021} (Fig.~\ref{fig:drift_in_channel}A). To this end, we fix the tumbling rate 
$\lambda = 1.33$ s$^{-1}$ and the channel depth $H=70$ $\upmu$m, consistent with Grognot et al.~\cite{Grognot2021} and the chemotactic memory $\chi= 4.0$ s$^{-1}$. 
We compare the drift component parallel to the surfaces, because the surface-induced torque is normal to the surfaces and modifies the orientation dynamics in planes parallel to them. The swimming component orthogonal to surfaces does not contribute to the drift because there is no preferred direction along the $z$ axis. To enable a direct comparison, we normalise both the theoretical prediction and the experimental observation by their maximum value. This approach allows us to obtain a drift velocity expression independent of the bacteria swimming speed $v_{\textsubscript{s}}$, the chemotactic response strength $\beta$ and the absolute concentration gradient magnitude $\|\nabla c\|$. The remaining dependency is on the bacterial aspect ratio $\delta$.

Hydrodynamic interactions with the confining surfaces modify the chemotactic drift in a distance-dependent manner (see~\eqref{eq:torque_h__sls} and Fig.~\ref{fig:drift_in_channel}A).  For the chosen set of parameters, the drift remains close to its bulk value when the distance from either boundary exceeds $10\,\upmu\mathrm{m}$. Closer to the walls, for distances in the $5 < h < 10\, \upmu$m range,  with the exact $h$ range depending on the bacterial aspect ratio $\delta$, the hydrodynamic torque becomes increasingly important and can reverse the direction of the drift (see Fig.~\ref{fig:drift_in_channel}A). This reversal in drift direction occurs at distances from the surface at which the strength of the hydrodynamically induced torque $\omega$, combined with the tumbling rate of the bacterial strains $\lambda$, leads to a negative drift (see~\eqref{eq:drift_speed_parallel}). Even closer to surfaces, at distances of the order of a few micrometres ($<5\,\upmu$m with these parameters), the drift becomes negligible, with cells trapped in circular trajectories. Overall, our theoretical predictions are in good agreement with the experimentally measured drift (Fig.~\ref{fig:drift_in_channel}A). This comparison should, however, be interpreted with caution. Our single-cell predictions are compared with experimental drift values averaged over spatial bins across the channel depth. Such spatial averaging may mask the negative drift predicted near the confining surfaces. 

We now calculate the impact of the channel height $H$ on the mean chemotactic drift for a bacterial population confined in a straight channel.
To this end, assuming that fast relaxation in the surface-normal direction sets a steady cell density profile,   we integrate the height-dependent drift velocity~(Fig.~\ref{fig:drift_in_channel}A) over the vertical distribution of bacteria within the confining channel. This distribution is, in general, not uniform: swimming bacteria accumulate near the channel surfaces and their concentration, $\rho$, decreases exponentially with distance $h$ from the surface~\cite{Berke2008},
\begin{equation}
 \rho(h) = \rho_0 \exp\Big[A\Big(\frac{1}{h} + \frac{1}{H-h}\Big)\Big] \:,\quad\quad A = \frac{3 p}{64\pi \nu D_{\perp}} \:, 
 \label{eq:density_bact_channel}
\end{equation}
where $\rho_0$ is the bulk bacterial concentration, $p$ is the strength of the force dipole imposed by the swimming bacteria on the fluid, $\nu$ is the fluid viscosity, and $D_{\perp}$ is the Brownian diffusivity in the direction normal to the surfaces~\cite{Berke2008}. This surface accumulation effect implies that the motility of a large fraction of the bacterial population is strongly influenced by surface interactions, suggesting that the presence of surfaces may have significant impact on the population-averaged drift velocity even in relatively thick channels.  
Using \eqref{eq:torque_h__sls} to relate the vertical position in the channel to the hydrodynamically induced angular speed $\omega(h)$, we therefore compute the average population drift velocity along the gradient as
\begin{equation}
\braket{v_{\mathrm{{d}}}^{\parallel}} = \frac{\int_0^H\,dh \,v_{\mathrm{{d}}}^{\parallel}(\omega(h))\rho(h)}{\int_0^H dh\: \rho(h)}\:,
\label{eq:drift_channel_3D}
\end{equation}
where $H$ is the height of the channel.

We consider pusher bacteria ($p = 0.1\:\upmu$m pN, $D_{{\perp}} = 0.1$ $\upmu\rm{m}^2$ s$^{-1}$ as in~\cite{Berke2008}) swimming in water ($\nu=1$\,mPa\,s) and we compute the average drift velocity following~\eqref{eq:drift_channel_3D}. We normalize the average drift velocity by its maximum value (i.e., the value reached at the farthest distance from the surfaces, $h=H/2$). 
We set the bacterial aspect ratio to $\delta = 1$ ($G = 0$; the analysis applies to any $\delta$) and the chemotactic memory to $\chi = 4$ s$^{-1}$, and consider the combined impact of the channel height $H$ and the bacterial reorientation rate $\lambda$ on the population-averaged drift velocity along the chemoattractant gradient (see Fig.~\ref{fig:drift_in_channel}B). Shallower channels and lower tumbling rates both lead to a stronger reduction of the average drift velocity. Under stronger confinement, a larger fraction of bacteria accumulate near the channel walls, where enhanced hydrodynamic torques suppress or redirect chemotactic drift. For a given channel height, longer runs correspond to lower drift velocities (see Fig.~\ref{fig:drift_in_channel}B). This result highlights how population-averaged drift measurements in confined geometries can underestimate bacterial chemotactic responses, as many bacteria swim close to surfaces, where hydrodynamic torques can suppress their net drift.

\subsubsection*{Chemotaxis in a thin liquid film}
Next, we consider hydrodynamic torque effects on bacteria confined within a thin liquid layer bounded by a gas--liquid interface and a solid--liquid interface. We model the chemical landscape as a steady-state concentration field generated by a point source. In contrast to solid–solid confinement, the hydrodynamic contributions from the liquid–solid and liquid–gas interfaces add constructively, resulting in a net torque acting on swimming bacteria~\cite{Mathijssen2016}. We assume that the fluid layer is sufficiently shallow to constrain bacterial motion to two dimensions. Under these conditions, we approximate the hydrodynamic torque acting on each bacterium as constant, since all bacteria are assumed to be located at the same distance from the two confining surfaces. This torque induces a constant angular velocity $\omega$, such that bacterial motion is described by the dynamics in~\eqref{eq:dynamics_2D}. Despite being simplified, this framework captures the landscape experienced by bacteria when both their motion and chemoattractant diffusion are constrained to two dimensions within a thin fluid layer. Such conditions arise in a variety of natural systems. On leaf surfaces, for example, plant-derived nutrients reach the leaf surface through stomata and wounds~\cite{Lindow2003, Fatima2015}, which can act as localized sources of chemoattractant~\cite{SantamariaHernando, Kroupitski2009}, while bacteria migrate in the liquid film that covers the leaf, bounded by solid and gaseous interfaces. In the host gut, bacteria swim near the interface between the dense mucus layer adjacent to epithelial cells and the less dense mucus region located a few tens of micrometres away from the epithelial surface~\cite{furter2019}, conditions in which their motion is characterized by curved trajectories~\cite{furter2019}. Similarly, in soil, bacteria navigate highly confined spaces~\cite{Bhattacharjee2021} while responding to chemoattractant gradients~\cite{Weigh2023}. 

The concentration field generated in two dimensions by a source of radius $r_0$ releasing chemicals at a constant rate is given by~\cite{crank1975}
\begin{equation}
c(r)=\frac{Q}{2\pi D}\ln\frac{r}{r_0},
\label{eq:conc_point}
\end{equation}
where $Q$ and $D$ are respectively the flux and the diffusion coefficient of the chemoattractant, $(x_0,y_0)$ is the position of the centre of the source, $r_0$ is the radius of the source, and $r$ is the radial distance from the centre of the source. To characterize the bacterial response, we decompose the average chemotactic drift velocity into radial and azimuthal components,
\begin{equation}
v_{\mathrm{{d}}}^{\mathrm{{r}}}=-\lim_{t\rightarrow\infty}\frac{\langle r(t)-r(0)\rangle}{t},
\end{equation}
and
\begin{equation}
v_{\mathrm{d}}^{\theta}
=
\lim_{t\rightarrow\infty}
\frac{
\left\langle
\displaystyle\int_0^t r(\tau)\dot{\theta}(\tau)\,d\tau
\right\rangle
}{t},
\end{equation}
corresponding, respectively, to radial drift along the chemical gradient, quantifying the migration toward or away from the source, and azimuthal drift, motion along concentration contours around the source. Here $\theta$ represents the azimuthal position of the bacteria around the source.
\begin{figure}[h!]
\centering
\def\svgwidth{\textwidth}
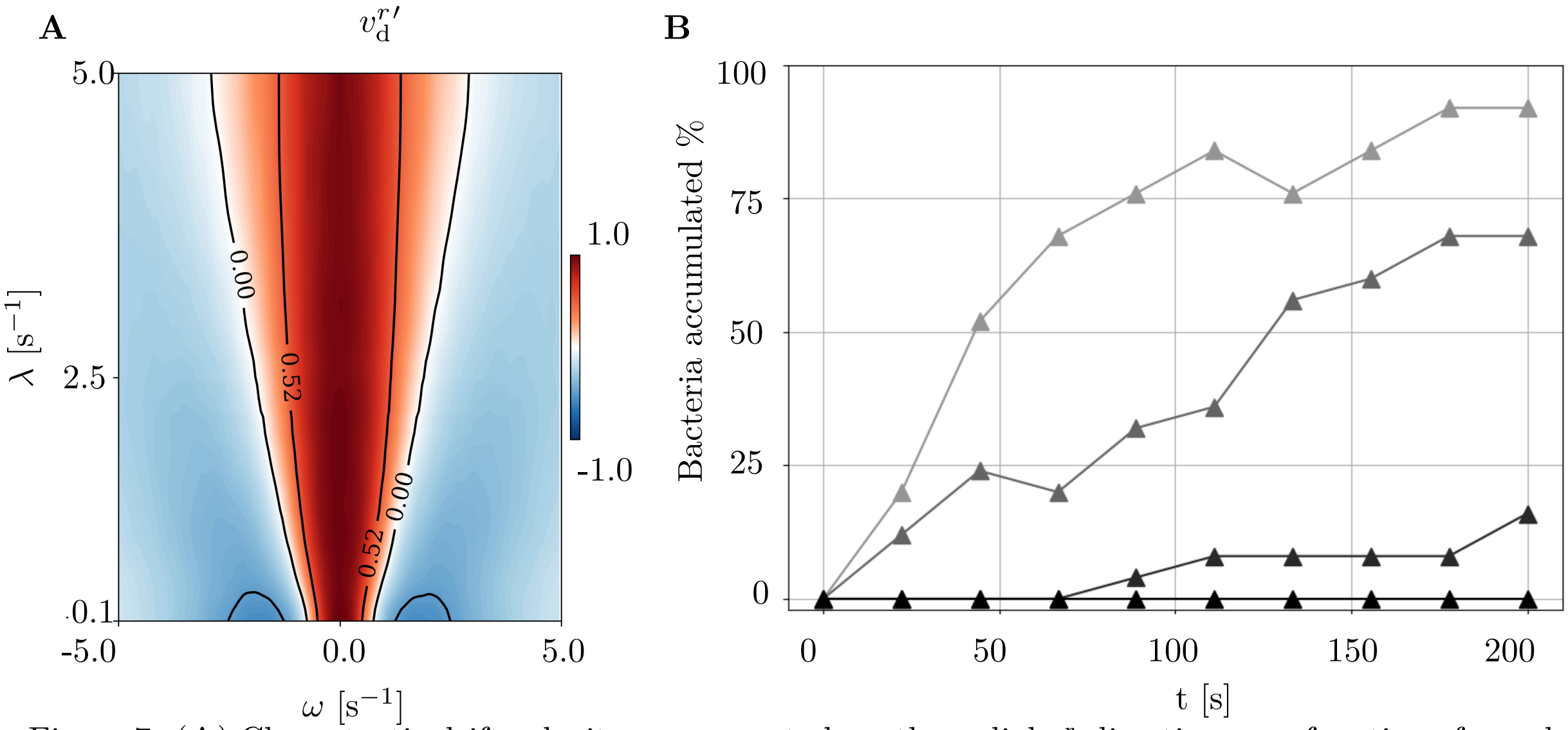
\caption{(\textbf{A}) Chemotactic drift velocity component along the radial $v_{\mathrm{{d}}}^{\rm{r}}$ direction, as a function of angular speed $\omega$ and tumbling rate $\lambda$, for a steady 2D point source of chemoattractant of radius $r_0 = 10\,\upmu$m, with the gradient fixed so that $\|\nabla c\| = 0.02\, \upmu$M $ \upmu$m$^{-1}$ at $r = 200\,\upmu$m (\eqref{eq:conc_point}). The colour scale represents the magnitude of the drift component normalized by the radial drift $v_{\mathrm{{d}}}^{\rm{r}}$ value in the absence of hydrodynamic torque, i.e. for $\omega = 0$, so that: $v_{\mathrm{{d}}}' = v_{\mathrm{{d}}} / v_{\mathrm{{d}}}^{r} (\omega = 0)$. Here, the chemotactic response strength $\beta =10$ $\upmu$M$^{-1}$, the bacterium’s chemotactic \lq{}memory\rq{} $\chi = 4$ s$^{-1}$, the bacterium swimming speed $v_\mathrm{{s}} = 12.3\, \upmu$m s$^{-1}$. (\textbf{B}) Accumulation of bacteria near a point source of chemoattractant for different angular speeds $\omega$. Curves show the percentage of simulated bacteria within a distance $r_{\rm lim} = 100\,\upmu$m from the source, as a function of time, for $\omega = 0.01$, $0.62$, $1.23$ and $3.69$ s$^{-1}$ (from light to dark grey with increasing $\omega$, as in Fig.~\ref{fig:fig_scheme}C). Bacteria are initially at a distance  $r_{\rm{initial}} = 200$ $\upmu$m. }
\label{fig:drift_speed_point_linear}
\end{figure}

We computed the drift velocity numerically as a function of the angular speed $\omega$ and the tumbling rate $\lambda$. Bacteria are initialized with random orientations at a distance $r_{\rm initial} = 200\,\upmu$m from the source, and the ratio $Q/D$ is chosen so that the radial concentration gradient at $r_{\rm initial}$ is $\|\nabla c\| = 0.02\,\upmu$M\,$\upmu$m$^{-1}$. For these parameters, the radial drift points towards the source for $|\omega| < 1.23$ s$^{-1}$, and becomes negligible at larger $|\omega|$ (Fig.~\ref{fig:drift_speed_point_linear}A). Increasing $|\omega|$ progressively redirects the chemotactic drift from radial migration into azimuthal motion around the source: for $1.23$ s$^{-1} < |\omega| < 5.0$ s$^{-1}$, bacteria drift along the concentration contours and remain at an approximately constant distance from the source.
We then fixed the tumbling rate to $\lambda = 1.0$ s$^{-1}$, representative of bacterial tumbling rates~\cite{berg1972, Pankratova2018}, and followed the accumulation of bacteria near the source over time (Fig.~\ref{fig:drift_speed_point_linear}B). Bacteria accumulate within $200$ s for $|\omega|$ up to $1.23$ s$^{-1}$, and accumulation slows as $|\omega|$ increases, because the radial component of the drift decreases. This is the radial counterpart of the behaviour in a linear gradient, where rotation reduces the drift along the gradient (Figs.~\ref{fig:fig_scheme}C and~\ref{fig:VdriftComp}A,B).

In thin liquid films, such as those covering leaf surfaces or bounding mucus layers, bacteria with intact chemotactic sensing may fail to reach the source of the chemoattractant or reach it only after long delays. Whether such a source is colonized thus depends not only on the chemical signal and on the chemotactic phenotype of the bacteria, but also on the physical properties of the hydrodynamic interactions experienced by the bacteria.
%
    
\section*{Discussion}

In this work, we derived a closed-form expression for bacterial chemotactic drift velocity that explicitly incorporates the effects of the hydrodynamic torque caused by nearby surfaces. Our results reveal how the purely physical effect of the presence of nearby surfaces can fundamentally alter the outcome of the chemotactic response. In addition to reducing the magnitude of the drift, the interaction between chemotactic motility and surface-induced hydrodynamic torques gives rise to unexpected phenomena, including a lateral drift that deflects the average movement of bacteria away from the chemical gradient. In the most pronounced cases, this deflection can be severe enough to redirect bacterial motion entirely, resulting in migration opposite to the imposed chemical gradient. 
This result demonstrates that the presence of surfaces can induce negative drift, away from a chemical agent, even when bacteria are attracted by that chemical agent. 

\begin{figure}[t]
		\centering
\def\svgwidth{0.65\textwidth}
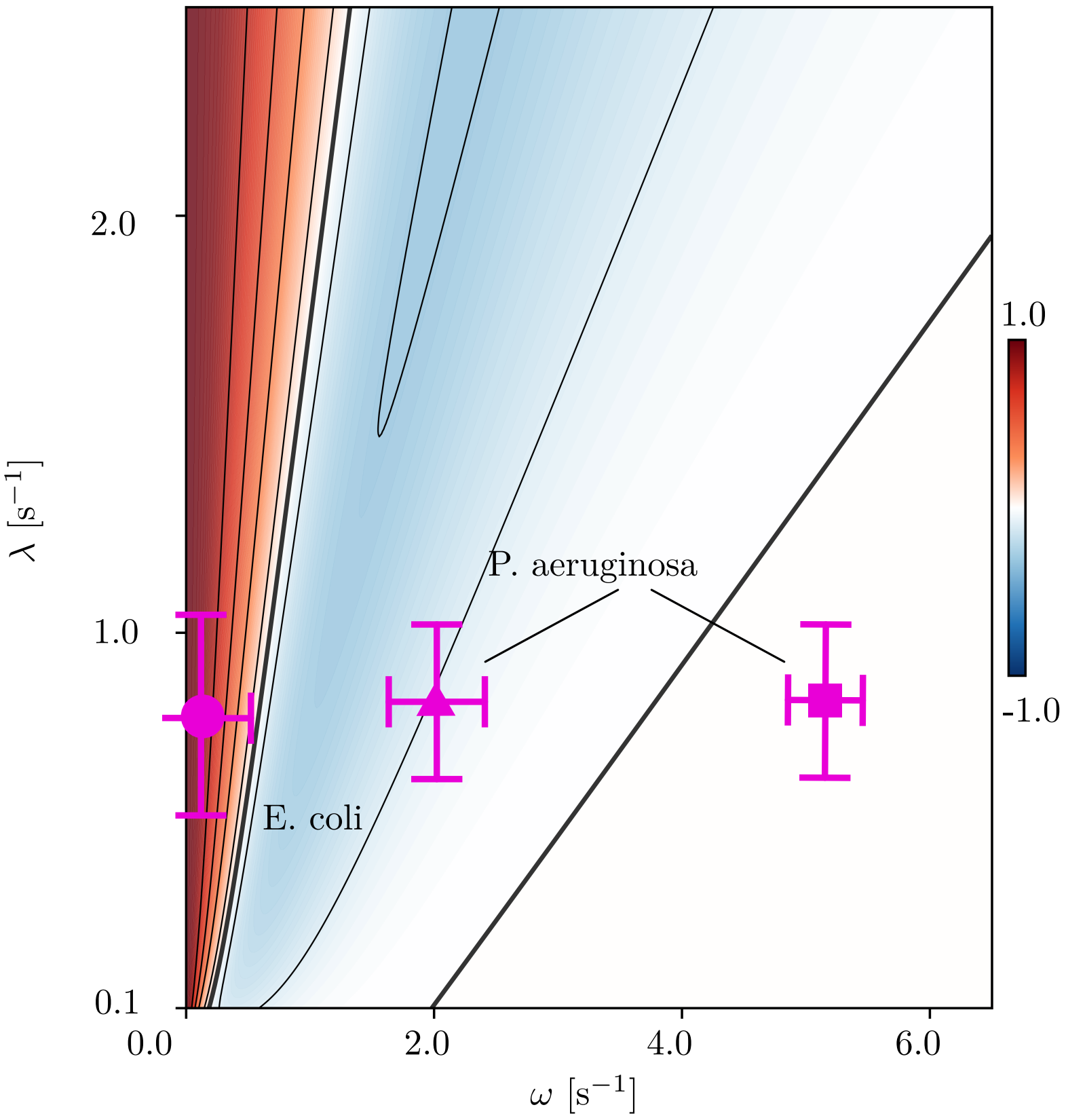
\caption{Theoretically predicted drift velocity (colour gradient) as a function of the angular speed $\omega$ and tumbling rate $\lambda$ (representing an extension of the parameter space shown in Fig.~\ref{fig:VdriftComp}A), relative to the drift velocity for $\omega = 0$. Here, thick lines represent contour lines for $v_{\textsubscript{d}}^{\parallel} = 0$. We superimpose on the theoretical phase diagram the experimentally measured values of rotational frequency and tumbling frequency for \textit{E. coli} swimming close to a liquid-solid surface~\cite{Makarchuk2019} and for \textit{P. aeruginosa} swimming close to an oil--water interface in its two possible swimming regimes (\textit{visitors}, triangle ($\triangle$), see Deng et al.~\cite{Deng2020} and Table~\ref{tab:bacteria_data_tab} and \textit{curly}, square ($\square$), see Deng et al.~\cite{Deng2020} and Table~\ref{tab:bacteria_data_tab}).}
		\label{fig:experimental_data}
	\end{figure}

We have shown that the tumbling rate $\lambda$, the angular speed $\omega$ induced by surface-generated hydrodynamic torques, and the chemotactic memory $\chi$ are the key parameters controlling both the magnitude and direction of the chemotactic drift. In particular, for parameter values representative of bacteria frequently inhabiting confined spaces, such as \textit{E. coli} and \textit{P. aeruginosa}, our analysis identifies subsets of the $(\lambda,\omega)$ parameter space in which drift along the chemical gradient is suppressed, redirected into a component perpendicular to the gradient, or reversed (Fig.~\ref{fig:experimental_data}). Furthermore, for the case of a point source constantly releasing chemoattractant, we predict that bacteria can undergo orbital motion along concentration isocontours: rather than migrating toward or away from the source, cells rotate around it while maintaining an approximately constant radial distance. In natural settings where nutrient sources are  localized, bacteria may therefore  circulate around sources without reaching them. This may also affect chemotaxis assays. Because the magnitude of the angular speed depends on the boundary slip condition, experimental measurements of chemotaxis may also be sensitive to the device surface properties, including coating, roughness, and material composition. 

We expect the negative chemotactic drift predicted by our model to be most relevant for bacteria that persist in near-surface regions, either because of geometric confinement or because surface interactions stabilise their trajectories close to boundaries. Experiments have shown that bacterial trajectories near surfaces are interrupted by tumbling events, which can reorient cells away from the boundary and promote their return to the bulk fluid~\cite{lemelle2020, Junot2022}. This mechanism can limit the residence time of bacteria in the near-surface region, such that the hydrodynamic torque and the resulting surface-induced negative chemotactic drift may act only for short time intervals. Nevertheless, experiments have also shown that \textit{E. coli} residence times on surfaces can be relatively long compared to typical run durations~\cite{Junot2022, Molaei2014}, with an average duration of $21$ s~\cite{Junot2022} and residence times of up to $373$ s~\cite{Junot2022}. 
To illustrate the size of this effect with measured parameters, we consider an angular velocity near the surface of $\omega = 0.8$ s$^{-1}$ (see Tab.~\ref{tab:bacteria_data_tab} and Makarchuk et al.~\cite{Makarchuk2019}) and a tumbling rate of $\lambda = 0.8$ s$^{-1}$~\cite{Junot2022}. For this representative parameter set, our theory predicts an approximately $20\%$ reduction in chemotactic drift compared with the bulk value.
Our theory also predicts that the bacterial aspect ratio influences the chemotactic drift velocity under confinement. The aspect ratios reported vary considerably between bacterial species, ranging from $\delta = 2$ -- $4$ for \textit{E. coli}~\cite{Liu2014, Grant2021}, $\delta = 2$ -- $3$ for \textit{C. crescentus}~\cite{Wright2016} and \textit{V. alginolyticus}~\cite{Xie2009}, and $\delta = 5$ -- $7$ for \textit{B. subtilis}~\cite{Ilkanaiv2017}. Across these ranges, the hydrodynamically induced angular velocity exhibits a marked dependence on aspect ratio~\cite{Mathijssen2016}. Combined with the non-uniform distribution of bacteria in confined environments (see~\eqref{eq:density_bact_channel}), these differences can change the chemotactic drift velocity by about $10\%$ among rod-shaped strains ($\delta\approx 2$--$5$), and by up to $20$--$25\%$ between nearly spherical ($\delta\approx 1$) and strongly elongated ($\delta\gtrsim 6$) cells in narrow solid--solid channels ($H\approx 20\,\upmu$m). At a solid--air interface the variation is smaller, below about $10\%$.

Finally, our theoretical predictions could be tested directly with existing single-cell tracking methods. We propose to track single cells in three dimensions in a stable linear gradient, as in the microfluidic assay of Grognot et al.~\cite{Grognot2021}, and to resolve trajectories by their distance from the surface. In each height bin, the rotation rate $\omega$ and reorientation rate $\lambda$ can be measured from the same trajectories as the two drift components, so that the deflection angle can be compared with the theoretical prediction, once the bacterial response rate $\chi$ is known. The rotation rate could then be varied through the distance from the surface, the viscosity of the medium, and the cell length, and the persistence through mutants with altered tumble bias. Literature values of $\omega$ and $\lambda$ (Table~\ref{tab:bacteria_data_tab} and~\cite{Makarchuk2019, Magariyama2005, Molaei2014, Lemelle2010, Lauga2006, Junot2022}) indicate that such experiments can access the relevant regimes: for \textit{E. coli}, cells within a few micrometres of a wall are expected to rotate fast enough to reverse the drift along the gradient (see Fig.~\ref{fig:experimental_data}), while the two swimming modes of \textit{P. aeruginosa} near surfaces~\cite{Deng2020} fall on opposite sides of the reversal (Fig.~\ref{fig:experimental_data}). Observing a transverse drift that changes sign with the surface boundary condition would establish that chemotaxis in structured environments is not set by biochemical signalling alone, but emerges from the coupling between sensing and the hydrodynamics of swimming near surfaces.

\section*{Author contributions}
T.R.: Conceptualization, methodology, software, investigation, writing, original draft; R.F.: Software, writing, review, editing; G.S.U.: Review, editing; R.S.: Review, editing.

\section*{Competing interests}
The authors declare no competing interests.
\section*{Data availability statement}
The analytical results supporting the findings of this study are provided as a supplementary Mathematica notebook accompanying this article.

\section*{Funding statement}
We acknowledge funding from a Gordon and Betty Moore Foundation Symbiosis in Aquatic Systems Initiative Investigator Award (GBMF9197; \url{https://doi.org/10.37807/GBMF9197}), the Simons Foundation through the Principles of Microbial Ecosystems (PriME) collaboration (grant 542395FY22), Swiss National Science Foundation grant $205321\_207488$, Swiss National Science Foundation Sinergia grant $CRSII5-186422$, and the Swiss National Science Foundation, National Centre of Competence in Research (NCCR) Microbiomes (no. $51NF40\_180575$), all to R.S.
\section*{Acknowledgements}
The authors acknowledge Dr. Jonasz Słomka for valuable discussions that contributed to the development of this work.

\bibliographystyle{unsrtnat}
\bibliography{ref}

%
%
\clearpage

\setcounter{page}{1}
\setcounter{figure}{0}
\setcounter{equation}{0}
\setcounter{section}{0}
\setcounter{table}{0}

\renewcommand{\thepage}{S\arabic{page}}
\renewcommand{\thefigure}{S\arabic{figure}}
\renewcommand{\thetable}{S\arabic{table}}
\renewcommand{\theequation}{S\arabic{equation}}
\renewcommand{\thesection}{S\arabic{section}}

\begin{center}
    {\Large \textbf{Supporting Information for}}\\[2ex]
    {\Large \textbf{Negative chemotactic drift induced by surface-driven hydrodynamic interactions}}\\[2ex]
    Tommaso Redaelli$^a$, Riccardo Foffi$^a$, Giovanni Stefano Ugolini$^a$ and Roman Stocker$^a$\\
    {\footnotesize $^a$Department of Civil, Environmental and Geomatic Engineering, ETH Zurich, Zurich, Switzerland.}
\end{center}

\section{Solution of the Fokker–Planck equation for a chiral bacterium in 2D}
\label{sec:fokker_plank_solution}

We begin by expressing the  Fokker–Planck equation for the time evolution of the probability $p(\ve r, \theta, t)$ of finding a bacterium at position $\ve r$, oriented as $\theta$, at time $t$, following the dynamics in~\eqref{eq:dynamics_2D}, as
\begin{align}\begin{split}
   p(\ve r, \theta,  t+dt) = \lambda dt\: \braket{p(\ve r, \theta - \gamma, t)}_{\gamma}+ (1-\lambda dt)\: \braket{p(\ve r - \Delta x, \theta -\Delta_{\theta}, t)}_{\Delta_{\ve r}, \Delta_{\theta}}  
   \label{eq:fokker_plank}
\end{split}\:.\end{align}
Here $\braket{\cdot}_i$ denotes the average over the distribution of $i$. The first term on the R.H.S. represents the probability that a bacterium in state ($\ve r, \theta - \gamma$) ends up in state ($\ve r, \theta$) due to a tumble of angle $\gamma$. The second term expresses the probability that a bacterium in state ($\ve r - \Delta_{\ve r}, \theta - \Delta_\theta$) evolves into state ($\ve r, \theta$) following~\eqref{eq:dynamics_2D}~\cite{Olsen2024}.

Expanding~\eqref{eq:fokker_plank} for small space translation $\|\Delta\ve{\hat x}\| \to 0$ and small reorientation $\Delta\theta\to 0$ and integrating over space variables, we derive the expression of the Fokker–Planck equation for the reorientation dynamics~\cite{Olsen2024}
\begin{align}
\partial_t p(\theta, t) = D_{\mathrm{r} }\partial_{\theta}^2 p(\theta, t) - \omega' \:\partial_\theta p(\theta, t)- \lambda p(\theta, t) + \lambda \int d\gamma s(\gamma)p(\theta - \gamma, t)
\label{eq:fokker_plank_angle_appendix}
\:,\end{align}
where $p(\theta, t)$ is the marginalized propagator of the angular dynamics~\cite{Olsen2024}. As already shown~\cite{Olsen2024}, this equation can be solved via the Fourier transform, providing the analytical definition of $p(\theta, t)$
\begin{align}
p(\theta, t) = \frac{1}{2\pi}\sum_{n=-\infty}^{\infty}e^{-\upmu_n t}e^{- i n \theta}
\label{eq:fokker_plank_solution_fourier}
\:,\end{align}
where $ \upmu_n = D\textsubscript{r} n^2 - i \omega' n + \lambda (1-2\pi \tilde{s}_n)$, with $\tilde{s}_n$ the Fourier components of the tumbling angle distribution $s(\gamma)$~\cite{Olsen2024}. The angular autocorrelation function can be computed as
\begin{equation}
    C(t'-t) = \int_0^{2\pi}d\theta\int_0^{2\pi}d\theta'\cos(\theta-\theta')p(\theta, t|\theta', t')p(\theta ', t')\:.
\end{equation}

\section{The chemotactic drift velocity kernel}
\label{sec:chemotaxis_calculation}

We now provide the analytical steps to derive the chemotactic drift for a run-and-tumble swimmer subjected to hydrodynamic torque in the limit of \lq{}weak chemotaxis\rq{}, i.e., chemotaxis happening in a weak linear gradient, for which $|\Delta(t)| \ll 1$~\cite{Locsei2007}. We assume the gradient is directed along $x$, therefore $\nabla c\: \| \:x$. Following~\cite{Locsei2007}, we define the drift velocity as
\begin{equation}
    v\textsubscript{d} = \frac{\braket{\Delta x\textsubscript{f}}}{\braket{t\textsubscript{f}}}\:,
    \label{eq:drift_speed_definition_S}
\end{equation}
where $\Delta x\textsubscript{f}$ is the displacement along the gradient direction $x$ during one run and $t\textsubscript{f}$ is the duration of the run. The symbol $\braket{}$ denotes expected value over multiple realizations. We calculate the drift for the case of bacteria forced to follow curved trajectories between tumbles, following~\eqref{eq:dynamics_2D}.

Consider a run commencing at $t=0$ at location $x=0$. During one run, the swimmer moves while subjected to Brownian reorientation and torque-imposed dynamics following~\eqref{eq:dynamics_2D} until it tumbles at time $t\textsubscript{f}$. The expected position of the bacterium at $t\textsubscript{f}$, $\braket{x\textsubscript{f}}$, is obtained by averaging over all possible paths traced by the bacterium in time $t\textsubscript{f}$~\cite{Locsei2007}
\begin{equation}
    \braket{x\textsubscript{f}} = \braket{\int_0^{\infty}dt\: x(t)p(t)}\:,
    \label{eq:expected_value}
\end{equation}
where $p(t)$ is the probability density function of the tumbling occurring at time $t$ and $\braket{\cdot}$ is the average over all paths. The tumbling rate is assumed to be Poisson distributed so that $p(t) = \lambda_t(t) \mathrm{{exp}}(\int_0^t-\lambda_t(t')dt')$, where $\lambda_t(t)$ is the time-dependent tumbling rate,~\eqref{eq:tumble_rate_time}. Applying integration by parts to~\eqref{eq:expected_value}, the drift velocity can be written as
\begin{equation}
    v\textsubscript{d} = \lambda \int_0^{\infty}dt \braket{w(t)e^{-\lambda t}\Big(1+ \lambda\int_0^t\Delta(t')dt'\Big)}\:,
    \label{eq:drift_speed_extended}
\end{equation}
where $w(t) = d x(t)/dt$.

We know that $\braket{w(t)} = v\textsubscript{s} \boldsymbol{\hat{x}}\cdot \braket{\boldsymbol{\hat{e}}(t)}$, where $\boldsymbol{\hat{e}}(t)$ is the unit vector indicating the swimming direction of the bacterium. Since the Brownian motion is isotropic, we can write
\begin{equation}
\braket{\boldsymbol{\hat{e}}(t)} = \braket{\boldsymbol{\hat{e}}(t)\boldsymbol{\hat{e}}(0^+)}\braket{\boldsymbol{\hat{e}}(0^+)}\:,
    \label{eq:swimming_direction_braket}
\end{equation}
where $\braket{\boldsymbol{\hat{e}}(0^+)}$ is the orientation of the bacterium after the last tumble. From~\eqref{eq:angle_correlation}, considering the real part of the correlation function, we can write
\begin{equation}
    \braket{w(t_2 - t_1)} = e^{-D_\mathrm{r} |t_2 - t_1|}\cos(\omega|t_2-t_1|)v_{\mathrm{s}}\boldsymbol{\hat{x}}\cdot\braket{\boldsymbol{\hat{e}}(0^+)}\:.
    \label{eq:expected_w}
\end{equation}
Inserting~\eqref{eq:expected_w} into~\eqref{eq:drift_speed_definition}, we can calculate the drift velocity kernel~\eqref{eq:kernel_rotation_drift_speed}.


\section{Drift velocity as function of the reorientation angle $\alpha$ and rotational diffusion $D_{\mathrm{r}}$}
\label{sec:drift_alpha_omega}
 
We here provide the  expression for the chemotactic drift in presence of a hydrodynamically induced torque $\omega$. Writing 
$\epsilon = \lambda(1-\alpha) + D_r$ and integrating the kernel expression with the response function,~\eqref{eq:chemo_response_function}~\cite{Locsei2007, Pankratova2018}, we obtain
 
\begin{align}
v_{\mathrm{{d}}}^{\parallel} &=  \beta \|\nabla c\|  v_\mathrm{{s}}^2  \lambda\frac{(1-\alpha)\,\chi^{2}}{2}\;
\frac{\epsilon(\epsilon+\chi)^{3} - 3(\epsilon+\chi)(2\epsilon+\chi)\,\omega^{2} + \omega^{4}}
{(\epsilon^{2}+\omega^{2})\left[(\epsilon+\chi)^{2}+\omega^{2}\right]^{3}} ,
\label{eq:VdriftDrAlphaOmegaParal}\\[4pt]
v_{\mathrm{{d}}}^{\perp} &= \beta \|\nabla c\|  v_\mathrm{{s}}^2  \lambda\frac{(1-\alpha)\,\chi^{2}}{2}\;
\frac{\omega\left[(\epsilon+\chi)^{2}(4\epsilon+\chi) - (4\epsilon+3\chi)\,\omega^{2}\right]}
{(\epsilon^{2}+\omega^{2})\left[(\epsilon+\chi)^{2}+\omega^{2}\right]^{3}} .
\label{eq:VdriftDrAlphaOmegaOrto}
\end{align}

Here $\|\nabla c\|$ is the magnitude of the chemotactic gradient, $\beta$ is the chemotactic strength, $v_\mathrm{{s}}$ the bacteria swimming speed  and $\chi$ the chemotactic memory.


\section{Numerical integration of the chemotactic response function (\eqref{eq:chemo_response_function})}
\label{sec:Numerical_simulation_appendix}

 As already shown~\cite{Kupferman2004, Grabert1977,Pankratova2018}, the chemotactic response function as in~\eqref{eq:chemo_response_function} can be integrated through an \lq{}embedding\rq{} technique (used, for instance, in stochastic calculus to compute coloured-noise correlations~\cite{Pankratova2018}). This allows us to rewrite the time non-locality of the kernel variation integration as a set of linear ordinary differential equations. The response function integration can be written as a sum of exponentials. The time evolution of each term of the sum satisfies a simple first order ordinary differential equation. Therefore, we can write the time evolution of the response as
\begin{equation}
\Delta(t) = k_1(t)- \frac{k_2(t)}{2} - \frac{k_3(t)}{4}\:.
\end{equation}
The terms $k_1(t), k_2(t), k_3(t)$ are auxiliary variables whose time dependence can be integrated as
\begin{equation}
	\begin{aligned}
	&\dot{k}_1(t)= -\lambda k_1(t) + c(t)\:,
\\
&\dot{k}_2(t)= -\lambda k_2(t) + k_1(t)\:,\\
&\dot{k}_3(t)= -\lambda k_3(t) + k_2(t)\:,
	\end{aligned}
\end{equation}
\begin{figure}[t]
    \centering
  \includegraphics[width=0.65\textwidth]{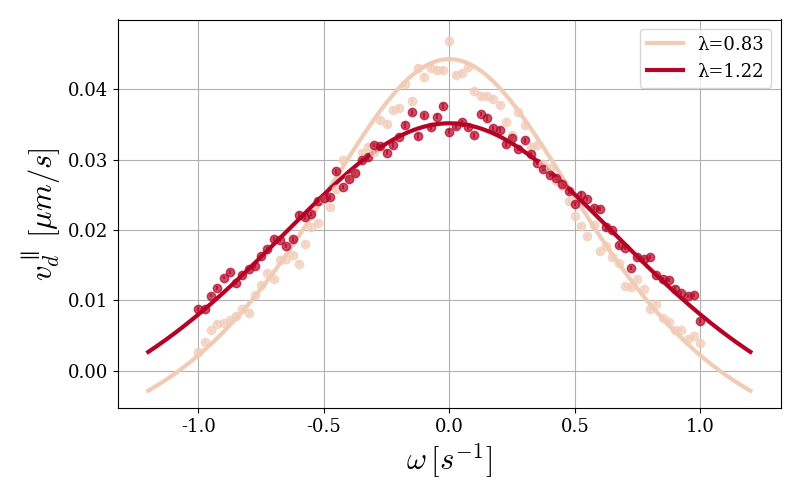} 
\caption{Drift velocity components $v\textsubscript{d}^{\parallel}$ and $v\textsubscript{d}^{\perp}$ as a function of the angular speed $\omega$. Points represent results from simulations, while lines are theoretical predictions as in ~\eqref{eq:drift_speed_parallel} and~\eqref{eq:drift_speed_ortho}. Other parameters are $\beta = 10$  $\upmu$M$^{-1}$, $\chi = 4$ s$^{-1}$, $v\textsubscript{s} = 12.3\,\upmu$m  s$^{-1}$, and $\|\nabla c\| = 0.02\,\upmu$M $\upmu$m$^{-1}$.}
\label{fig:omega_single}
\end{figure}
where $c(t)$ is the local concentration field. In Fig.~\ref{fig:omega_single}, simulation results are shown. For these simulations, bacteria are initially at position $\ve{r} = \ve{0}$, the kernel is initialized at the concentration $c(\ve{r} =\ve{0})$  and simulations are run  for $T = 100/\lambda$. We run simulations for a total of $N = 10^5$ bacteria, with timestep $\Delta t = 0.01$ s, swimming velocity $v\textsubscript{s} = 12.3\, \upmu$m $s^{-1}$ in a linear chemoattractant gradient. At each time step, a bacterium tumbles with probability $1 - \exp(-\lambda_\mathrm{t}\Delta t)$. As shown, the agreement with theoretically predicted drift is excellent.

\section{The effect of the parameter $\beta$}
\label{sec:beta_parameter}

\begin{figure}[t]
    \centering
  \includegraphics[width=0.65\textwidth]{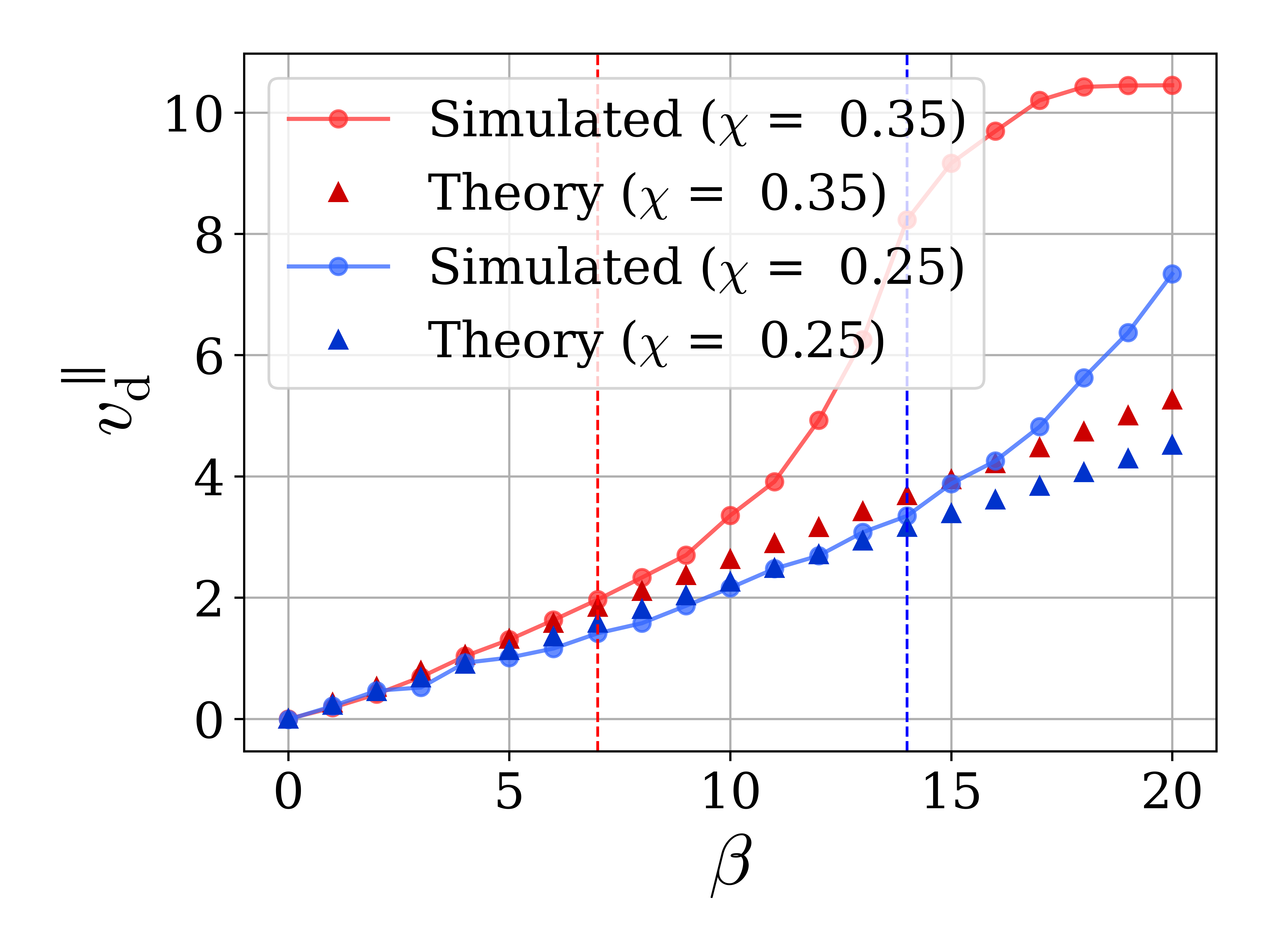} 
        \caption{The magnitude of the chemotactic drift parallel to the gradient $v\textsubscript{d}^{\parallel}$ as a function of the response parameter $\beta$. For different values of the memory duration $\chi$, the agreement between theory and numerical simulations deteriorates at different values of $\beta$ (dashed vertical lines).}
\label{fig:beta_dependence}
\end{figure}

The magnitude of the chemotactic drift components~\eqref{eq:drift_speed_parallel} and~\eqref{eq:drift_speed_ortho} depends on the gradient intensity $\|\nabla c\|$, the chemotactic response strength $\beta$, the chemotactic memory $\chi$ and the square of the swimming speed $v\textsubscript{s}$ of the bacterium. Our analytical calculations are valid in the limit $\Delta(t) \ll 1$. In the expression for the drift velocity, $\beta$ and $\lVert\nabla c\rVert$ enter multiplicatively and thus play equivalent roles in determining the overall drift magnitude. Consequently, varying $\beta$ provides a convenient means of probing the regime in which the weak-gradient approximation remains valid and thus where our theory applies. As shown in Fig.~\ref{fig:beta_dependence}, the numerical results increasingly deviate from analytical predictions  with increasing $\beta$ and $\chi$.

Based on this analysis, all simulations presented in this manuscript are performed with fixed parameter values $\beta = 10$  $\upmu$M$^{-1}$ and $\chi = 4$ s$^{-1}$, which ensures consistency with the theoretical assumptions underlying our analytical framework.

\section{Experimentally measured values of angular speed $\omega$ and tumbling frequency $\lambda$ close to surfaces}
\label{sec:bacteria_data}
The swimming characteristics of various bacterial strains have been measured experimentally (see Table~\ref{tab:bacteria_data_tab}). Reported values include strains of the genera \textit{Vibrio} and \textit{Pseudomonas}, and of \textit{Escherichia coli}. In particular, Utada et al.~\cite{utada2014} analysed bacterial trajectories near surfaces and identified two distinct classes of swimmers based on trajectory curvature. Cells exhibiting a gyration radius---defined as the radius of the best-fitting circle to curved runs---larger than $8\,\upmu$m were classified as exhibiting weakly curved trajectories, termed \lq{}roaming\rq{} behaviour. In contrast, trajectories with higher curvature and gyration radii below $8\,\upmu$m were classified as \lq{}orbiting\rq{}.  In Deng et al.~\cite{Deng2020}, \textit{Pseudomonas aeruginosa} cells were classified according to the time spent close to the surface. Cells swimming towards and away from surfaces, with a mean time spent adjacent to surfaces of $3$ s, were labelled \lq{}visitors\rq{}, whereas those swimming for longer close to the surface were termed \lq{}curly\rq{}. Additionally, cells exhibiting persistent surface-associated motion, showing negligible net motion along the surface, were named \lq{}pirouettes\rq{}. Measured parameters include average swimming speed $v\textsubscript{s}$, gyration radius $r$, angular speed $\omega$, and mean run duration $\tau$ (the inverse of the mean tumbling rate), as well as information about flagellar topology and motility pattern. To infer chemotactic drift velocity as in Fig.~\ref{fig:experimental_data}, we used experimentally determined values for $\omega$ and $\lambda = \tau^{-1}$.
\begin{table}[h!]
\centering
\footnotesize
\setlength{\tabcolsep}{4pt}
\begin{tabular}{||c|c|c|c|c|c|c|c||}
\hline
Strain & $v\textsubscript{s}$ & $r$ & $\omega$ & $\tau$ & Flagellar arrangement & Motility pattern& Reference \\
 & [$\upmu$m/s]  & [$\upmu$m] & [rad/s] & [s] & & & \\
\hline
\textit{V. cholerae} orbiting & $\leq 80$ & $2.6 \pm 2.9$ & 33$^*$ & 0.62 & polar monotrichous & RR & \cite{utada2014} \\
\textit{V. cholerae} roaming & $\leq 80$ & $>8 $ & 12.5$^*$ & 0.62 &  polar monotrichous & RR & \cite{utada2014} \\
\textit{V. alginolyticus} & $50 \pm 10$ & 5 & 18.85$^{*}$ & 2.5 &  polar monotrichous & RRF & \cite{Magariyama2005} \\
\textit{P. aeruginosa} visitors & $27 \pm 7$ & $> 10$ & 2.7 & - & polar monotrichous & RR & \cite{Deng2020} \\
\textit{P. aeruginosa} curly & $16.76 \pm 6.8$ & 3.03$^{*}$ & 6.84 & 1.1 & polar monotrichous & RR & \cite{Deng2020}  \\
\textit{E. coli} & $11 \pm 4$ & - & $0.8 \pm 0.5$ & - &  peritrichous& RT & \cite{Makarchuk2019} \\
\textit{E. coli} & 16.6 $\pm$ 1.76 &20-30 & - & - & peritrichous& RT & \cite{Frymier1995, berg1990, Lauga2006} \\
\hline
\end{tabular}
\caption{Experimentally measured swimming characteristics of different bacterial strains. Abbreviations for motility pattern: RR run-reverse motility; RT run-and-tumble; RRF run-reverse-flick. Values marked with \lq{}$^*$\rq{} were calculated from published data. Curvature radius calculated as the inverse of the curvature $\kappa$, the angular speed calculated as $\omega = v\textsubscript{s}/r$.}
\label{tab:bacteria_data_tab}
\end{table}

\end{document}